\documentclass[%
reprint,
superscriptaddress,
showkeys,
twoside,
nofootinbib,
 amsmath,
 amssymb,
 aps,
 prd,
]{revtex4-2}

\usepackage[english]{babel}
\usepackage[utf8]{inputenc}
\usepackage[T1]{fontenc}

\usepackage{graphicx}

\usepackage{booktabs}

\usepackage[pdftex, pdftitle={Article}, pdfauthor={Author}]{hyperref}

\usepackage{journals}

\usepackage{dcolumn}

\usepackage[capitalize]{cleveref}

\usepackage{bm}

\usepackage{xcolor}

\usepackage{marvosym}

\newcommand{\etal}{{\it et al. }}
\newcommand{\dif}{\mathop{}\!\mathrm{d}}

\newcolumntype{d}[1]{D{.}{.}{#1}}
\newcommand{\mc}[1]{\multicolumn{1}{c}{#1}}

\newcommand{\unit}[1]{%
    \ensuremath{\, \mathrm{#1}}}

\newcommand{\mcA}{\mathcal{A}}
\newcommand{\mcB}{\mathcal{B}}
\newcommand{\mcH}{\mathcal{H}}
\newcommand{\mcK}{\mathcal{K}}
\newcommand{\mcL}{\mathcal{L}}
\newcommand{\mcM}{\mathcal{M}}
\newcommand{\mcP}{\mathcal{P}}
\newcommand{\mcQ}{\mathcal{Q}}
\newcommand{\mcW}{\mathcal{W}}
\newcommand{\mcX}{\mathcal{X}}
\newcommand{\mcY}{\mathcal{Y}}

\begin{document}

\title{Stable time evolution of perturbations of rapidly rotating neutron stars in full general relativity}

\author{Christian J. Kr\"uger}
    \email{chr.krueger@uni-tuebingen.de}
    \affiliation{High Performance and Cloud Computing Group ZDV, University of T\"ubingen, 72076 T\"ubingen, Germany}
    
\date{\today}

\begin{abstract}
We present a number of modifications to a previously published set of time evolution equations that govern perturbations of arbitrarily rotating neutron stars in full general relativity. These changes remove several sources of instabilities that were inherent to the previous formulation. In the hydrodynamics, an energy functional shows that standard artificial viscosity may inject energy into the system; a suitably weighted alternative is purely dissipative. We further reformulate the fluid equations to eliminate a cancellation error in the outer layers of the star, and adopt fourth-order weighted Kreiss-Oliger dissipation whereby physical modes are much less damped than by second-order viscosity. In the spacetime evolution, we control gauge violations through constraint damping and suppress residual gauge modes by replacing the Hilbert gauge with a damped gauge. With the resulting scheme, perturbations can be evolved stably on rotating neutron star models where this previously failed, allowing a reliable extraction of their mode frequencies.
\end{abstract}


\maketitle

\section{Introduction}

Oscillations of neutron stars are thought to be a promising source of gravitational waves (GWs) and their frequencies and damping times carry information about the stellar structure and hence the equation of state. Some modes may become unstable through the Chandrasekhar-Friedman-Schutz (CFS) mechanism \cite{1970PhRvL..24..611C, 1975ApJ...199L.157F, 1978ApJ...222..281F}. The $r$-mode is unstable at any rotation rate and may drive continuous GW emission \cite{1998ApJ...502..708A, 1998PhRvD..58h4020O}, while the $f$-mode may become unstable in fast rotating stars, in particular, in the remnants of neutron star mergers \cite{1995ApJ...442..259L, 2011PhRvL.107j1102G}.

The determination of these oscillations in general relativity is mathematically and numerically highly challenging. The foundations were laid in the 1960s \cite{1967ApJ...149..591T, 1968ApJ...152..673T} and the first calculation of $f$-mode frequencies followed in the 1980s \cite{1983ApJS...53...73L, 1985ApJ...292...12D}. Subsequent work revealed the spacetime ($w$ and $w_{II}$) modes \cite{1992MNRAS.255..119K, 1993PhRvD..48.3467L} and improved the accuracy of the exterior solution \cite{1995MNRAS.274.1039A}. Furthermore, the first time evolutions of the perturbation equations were performed \cite{1998PhRvD..58l4012A}.

Rapid rotation considerably complicates the problem. A breakthrough was the time evolution of perturbations of fast rotating neutron stars in the Cowling approximation, in which the spacetime is considered static \cite{2008PhRvD..78f4063G, 2010PhRvD..81h4019K}; the corresponding eigenvalue problem has also been solved \cite{2007PhRvD..75d3007B}. Non-linear simulations in full general relativity have been used to locate the onset of the CFS instability of the $f$-mode in polytropic
stars \cite{2010PhRvD..81h4055Z}. In perturbation theory, a fully dynamic spacetime has been included in the time evolution \cite{2020PhRvD.102f4026K}, which yielded mode spectra, critical values for the CFS instability and universal relations for gravitational wave asteroseismology \cite{2020PhRvL.125k1106K}. More recently, the problem has been addressed with a Ritz-Galerkin method \cite{2026arXiv261103986G} and via non-linear time evolutions \cite{2026arXiv261225462K}.

The formulation presented in Ref.~\cite{2020PhRvD.102f4026K} gives accurate mode frequencies for many stellar models, but for many others spurious, exponentially growing modes prevent their extraction. This particularly affects massive and compact stars, which are of great interest both as possible merger remnants and for constraining the equation of state. In this paper, we identify the sources of this growth and remove them. In the hydrodynamics, these are an artificial viscosity that can inject energy and a cancellation error in the steep outer layers of the star; in the spacetime evolution, they are gauge violations and residual gauge modes. We address them with weighted Kreiss-Oliger dissipation, a reformulation of the fluid equations, constraint damping, and a damped gauge.

In Sec.~\ref{sec:formulation}, we present a brief summary of the formulation of the problem. Sec.~\ref{sec:num_errors} is devoted to issues with the numerical implementation of the hydrodynamics; modifications to the hydro equations carry over immediately to the full problem. After discussing the Cowling special case, we move on to discuss issues with the Hilbert gauge and its residual gauge freedom in Sec.~\ref{sec:gauge_freedom}. In Sec.~\ref{sec:eq_summary}, we provide a summary of the proposed changes to the time evolution equations. We compare results of the present code with the prior implementation and show a convergence test in Sec.~\ref{sec:results}. We conclude the study with a summary and discussion in Sec.~\ref{sec:discussion}.

As the present work is built as an extension to Ref.~\cite{2020PhRvD.102f4026K}, we will refer to that reference as ``Paper~I''.

Unless noted otherwise, we employ units in which $c = G = M_\odot = 1$.

\section{Formulation}
\label{sec:formulation}

The mathematical formulation of the problem and the technical description of the time evolution code we developed, including convergence tests, are given in Paper~I; nonetheless, we repeat the fundamentals here for completeness.

We work with the Einstein equations along with the law for the conservation of energy-momentum,
\begin{equation}
    G_{\mu\nu} = 8\pi T_{\mu\nu}
    \quad\text{and}\quad
    \nabla_\mu T^{\mu\nu} = 0.
    \label{eq:Einstein}
\end{equation}
We restrict ourselves to the study of small perturbations around equilibrium configurations which allows us to linearise Eq. \eqref{eq:Einstein}. The stationary and axisymmetric background configuration is described in quasi-isotropic coordinates of the form \cite{1970CMaPh..17..233C, 1971ApJ...167..359B, FriedmanStergioulas2013}
\begin{align}
    ds^2 & = - e^{2\nu} dt^2 + e^{2\psi} r^2 \sin^2 \theta
             (d\varphi - \omega dt)^2 \nonumber \\
         & \qquad + e^{2\mu} (dr^2 + r^2 d\theta^2),
           \label{eq:metric}
\end{align}
and the neutron star is modelled as a perfect fluid for which the corresponding energy-momentum tensor  takes the form
\begin{equation}
    T^{\mu\nu} = (\epsilon + p) u^\mu u^\nu + p g^{\mu\nu},
    \label{eq:Energy-Momentum}
\end{equation}
where $\epsilon$ is the energy density, $p$ is the pressure, and $u^\mu$ is the 4-velocity of the fluid. We generate equilibrium configurations of uniformly rotating neutron stars by means of the \texttt{rns}-code \cite{1995ApJ...444..306S, rnscode}, which we have modified to suit our demands. 

The fluid perturbations that are evolved in time consist of four selected components of the perturbed energy-momentum tensor. In particular, we decompose the perturbed energy-momentum tensor $\delta T^{\mu\nu}$ as
\begin{align}
    \delta T^{\mu\nu} = \delta T^{\mu\nu}_{\rm C} - p h^{\mu\nu},
\end{align}
where $\delta T^{\mu\nu}_{\rm C}$ denotes the portion of the perturbed energy-momentum tensor independent of metric perturbations, i.e., the same expression as observed in the Cowling approximation \cite{2005JPhCS...8...71K, 2010PhRvD..81h4019K}. We define $Q_1 := \delta T_C^{tt}$, $Q_2 := \delta T_C^{t\varphi} r \sin\theta$, $Q_3 := \delta T_C^{tr}$, $Q_4 := \delta T_C^{t\theta} r$.

We decompose the metric in its background $g^{(0)}_{\mu\nu}$ and perturbative part $h_{\mu\nu}$
\begin{align}
    g_{\mu\nu}
    & = g^{(0)}_{\mu\nu} + h_{\mu\nu}.
\end{align}
Paper~I employed the Hilbert gauge, for which it is advantageous to introduce the trace-reversed metric perturbations
\begin{align}
    \phi_{\mu\nu}
    & := h_{\mu\nu} - \frac{1}{2} g^{(0)}_{\mu\nu} h,
\end{align}
where $h := g^{\mu\nu} h_{\mu\nu}$ is the trace of the metric perturbations. The Hilbert gauge demands that the gauge vector $f_\mu$ vanishes,
\begin{align}
    f_\mu
    & := \nabla^\nu \phi_{\mu\nu} = 0.
\end{align}
In order to denote the ten components of the spacetime perturbations, we use the variables $\mathcal{A}, \mathcal{B}, \mathcal{H}, \mathcal{K}, \mathcal{L}, \mathcal{M}, \mathcal{P}, \mathcal{Q}, \mathcal{W}, \mathcal{Y}$. As we continue to use the exact same definitions as before, we refer the reader to their exact definition as provided in Sec.~II~A in Paper~I.

\section{Stabilising the hydrodynamics}
\label{sec:num_errors}

A stable time evolution including dynamic spacetime obviously rests on a stable hydrodynamic evolution in the first place. In other words, if the simulations in the Cowling approximation are not stable, we should not expect fully relativistic simulations to run flawlessly. It turns out that a straightforward implementation of the time evolution equations with plain artificial viscosity \cite{2005JPhCS...8...71K, 2010PhRvD..81h4019K} is not guaranteed to be stable and dissipative. Throughout this paper, \emph{artificial viscosity} (AV) denotes dissipation involving second spatial derivatives, and \emph{Kreiss-Oliger} (KO) dissipation the variant with fourth derivatives \cite{KreissOliger1973}.

In this section, we restrict ourselves to the Cowling approximation. We will first demonstrate that standard artificial viscosity may strongly violate the energy conservation and even feed energy into the system; second, we identify a truncation error in the equation for $Q_3$, which can be avoided by a reformulation of the equation.

\subsection{The non-rotating limit}

With the spacetime being static, the fluid perturbations are governed by the perturbed law of energy-momentum conservation, $\nabla_\mu \left( \delta T^{\mu\nu}\right) = 0$ and the resulting set of equations can be found in Refs.~\cite{2005JPhCS...8...71K, 2010PhRvD..81h4019K}; note that the definitions of $Q_2$ and $Q_4$ (and also of $Q_5$, which, however, is not used here) in these publications differ slightly (factors of $r$ and $\sin\theta$) from the definitions employed in the present study.

The time evolution of these equations has been stabilised by employing artificial viscosity \cite{2010PhRvD..81h4019K}; however, the time evolutions have not been stable for all background configurations of interest: problems such as spurious exponentially growing modes have made the investigation of the dynamics of particular neutron star models difficult to impossible. In the following, we will present issues with the implementation of the equation and potential remedies.

Although the problems mostly affect rotating stars, they are already present in the non-rotating case. For clarity, we therefore restrict ourselves to the non-rotating limit, $\Omega = 0$; in this case, the frame-dragging potential $\omega$ vanishes, too, the background quantities have no $\theta$-derivative and $\psi = \mu$. However, we only set $\Omega = \omega = 0$ to simplify the perturbations for arbitrary rotation, leave the $\theta$-derivatives intact and pretend that $\psi \ne \mu$. This results in only a few additional terms but allows us to see some details that would otherwise be hidden. The simplified system reads
\begin{align}
    \partial_{t} Q_1
    & = - \frac{i m}{r \sin\theta} Q_2 - \partial_{r} Q_3
    - \frac{1}{r} \partial_{\theta} Q_4
    \nonumber\\
    & \quad
    - \left[ \partial_{r} \psi + 2 \partial_{r} \mu + 3 \partial_{r} \nu + \frac{2}{r} \right] Q_3
    \nonumber\\
    & \quad
    - \frac{1}{r} \left[ \partial_{\theta} \psi + 2 \partial_{\theta} \mu + 3 \partial_{\theta} \nu + \cot\theta \right] Q_4,
    \label{eq:q1_orig}
    \\
    \partial_t Q_2
    & = - \frac{e^{-2\psi+2\mu}}{r\sin\theta} im Q_6,
    \label{eq:q2_orig}
    \\
    \partial_t Q_3
    & = - \partial_r Q_6
    \nonumber\\
    & \quad
    - \left[
        e^{-2\mu+2\nu}\partial_r\nu
    \right] Q_1
    - \left[
        \partial_r\nu + 2\partial_r\mu
    \right] Q_6,
    \label{eq:q3_orig}\\
    \partial_t Q_4
    & =
    -\frac{1}{r}\partial_\theta Q_6
    \nonumber\\
    & \quad
    - \frac{1}{r}
      \left\{
        e^{-2\mu+2\nu}\partial_\theta\nu
    \right\} Q_1
    - \frac{1}{r} \left[
        \partial_\theta\nu
        + 2\partial_\theta\mu
    \right] Q_6.
    \label{eq:q4_orig}
\end{align}
We assume each perturbation variable to have a harmonic $e^{i m \varphi}$ dependence; hence, factors of $im$ appear instead of $\varphi$-derivatives. In the numerical implementation, each of the four evolution equations is equipped with a dissipative term of the form $+\alpha_n \partial_s^2 Q_n$ (where $s$ is the radial grid coordinate). The algebraic relation linking the pressure perturbation $Q_6$ to $Q_1$ and $Q_2$ simplifies to
\begin{align}
    Q_6
    & = e^{-2\mu+2\nu}c_s^2 Q_1,
    \label{eq:q6_orig}
\end{align}
where $c_s$ is the speed of sound.

We will now introduce several auxiliary quantities that allow us to write this considerably simplified system of equations in an even more compact way. This is not strictly necessary for the analysis but simplifies the calculations substantially and removes unnecessary clutter. Furthermore, some of these quantities will turn out to be crucial when constructing remedies of the issues with the original implementation. We define the four combinations of background quantities
\begin{align}
    V 
    & := r^2 \sin\theta e^{\psi + 2\mu + 3\nu},
    \\
    \gamma
    & := e^{2\psi-2\mu},
    \\
    W
    & := e^{-2\mu} \left(\epsilon + p \right),
    \\
    g
    & := e^{-2\mu + 2\nu} c_s^2,
\end{align}
and also one perturbative quantity
\begin{align}
    \Pi := \frac{Q_6}{W}.
\end{align}

With these definitions, the perturbation equations \cref{eq:q1_orig,eq:q2_orig,eq:q3_orig,eq:q4_orig,eq:q6_orig} can be written as
\begin{align}
    \partial_{t} Q_1
    & = - \frac{i m}{r \sin\theta} Q_2
    - \frac{1}{V} \partial_r \left( V Q_3 \right)
    - \frac{1}{rV} \partial_\theta \left( V Q_4 \right),
    \label{eq:q1_compact}\\
    \partial_t Q_2
    & = - \frac{im}{\gamma r \sin\theta} Q_6,
    \label{eq:q2_compact}\\
    \partial_t Q_3
    & = - W \partial_r \Pi,
    \label{eq:q3_compact}\\
    \partial_t Q_4
    & = - \frac{W}{r} \partial_\theta \Pi,
    \label{eq:q4_compact}
\intertext{along with the algebraic relation}
    Q_6
    & = g Q_1.
    \label{eq:q6_compact}
\end{align}
With the perturbation equations in this simple form, we can now perform an analysis of potential issues.

\subsection{An energy functional}

The main issue with the simulations has been spurious growing modes that spoil the time signal and make a frequency extraction near-impossible. Hence, we need to analyse the energy $E$ of the system and how it changes over time. To do this, we need an energy functional given by
\begin{equation}
    E = \int
        \left[
            a_1 |Q_1|^2 + a_2 |Q_2|^2 + a_3 |Q_3|^2 + a_4 |Q_4|^2
        \right] \dif r \dif \theta,
\end{equation}
where the $a_n = a_n(r,\theta) \ge 0$ are hitherto unknown real functions which are independent of time. In the rotating case, the upper limit of the radial integral would be $R(\theta)$ and we would need an additional cross term containing the product $Q_1^*Q_2$, but otherwise the calculation would work essentially identically. We demand $\dif E /\dif t = 0$ for any solution of the perturbation equations since we work in the Cowling approximation where no dissipative forces are present. It can be shown that this requirement translates, up to a constant factor, into the coefficients
\begin{align}
    a_1
    & = \frac{Vg}{W},
    &
    a_2
    & = \frac{V\gamma}{W},
    &
    a_3
    & = \frac{V}{W},
    &
    a_4
    & = \frac{V}{W},
\end{align}
Let us now investigate some properties of this energy functional. Given the expressions for the coefficients $a_n$, it is clear that they are, as required, all positive inside the star and hence we have
\begin{equation}
    E \ge 0.
\end{equation}
Furthermore, we have $E = 0$ if and only if all $Q_n = 0$.

In order to check how the energy changes over time, we need the identity
\begin{align}
    \partial_t \left( a |Q|^2 \right)
    & = 2 a \mathrm{Re} \left( Q^* \partial_t Q \right),
\end{align}
which is true for time-independent, real $a$ and complex-valued, time-dependent functions $Q$. We are now interested in the change of energy over time, $\dif E/\dif t$; swapping the temporal derivative with the integration, we can use the relation above to create terms like $Q_i^* \partial_t Q_i$ in the integrand. After plugging in the time evolution equations, cf.~\cref{eq:q1_compact,eq:q2_compact,eq:q3_compact,eq:q4_compact,eq:q6_compact}, and combining terms, we arrive at the simple expression
\begin{align}
    \frac{\dif E}{\dif t}
    &
    = -2 \mathrm{Re} \int
    \left[
        \partial_r (V Q_3 \Pi^*)
        + \partial_\theta (\frac{V}{r} Q_4 \Pi^*)
    \right] \dif r \dif \theta.
\end{align}
Both of the terms in the integrand are total derivatives; hence, after splitting the expression into two integrals and reversing the integration order on the second term, the inner integrals can immediately be evaluated and yield only boundary values as contribution. For the first integral (radial integration performed), we have that $V = 0$ at the centre of the star since $V \propto r^2$ and $Q_3 = 0$ as a surface boundary condition; the second integral (polar integration performed) vanishes since $V = 0$ at the rotation axis since $V \propto \sin\theta$ and at the equatorial plane we have $Q_4 = 0$ for even perturbations and $\Pi = \Pi(Q_1, Q_2) = 0$ for odd perturbations.

Altogether, we have shown that our perturbation equations do not change the energy in the system as calculated from our energy functional, i.e.,
\begin{align}
    \frac{\dif E}{\dif t} = 0,
\end{align}
as it should be in the Cowling approximation.

\subsection{From plain to weighted artificial viscosity}

We can now investigate how plain artificial viscosity, i.e., an additional term $+\alpha \partial_s^2 Q_n$, impacts the energy of the system. For clarity, we demonstrate this for the $Q_3$ equation in the non-rotating case; the other perturbation variables can be treated analogously. In the rotating case, the energy functional acquires a cross term $Q_1^* Q_2$, which makes the calculation more involved; the underlying idea as well as the conclusion remain the same: suitably weighted dissipation does not generate energy. Since we have shown that $\dif E/\dif t = 0$ when substituting the evolution equations, it suffices to consider only the added term $\partial_t Q_3 = \alpha_3 \partial_s^2 Q_3$:
\begin{align}
    \frac{\dif E}{\dif t}
    & = \frac{\dif}{\dif t} \int \frac{|Q_3|^2}{W} \dif s
    = \int \frac{2 \mathrm{Re} \left( Q_3^* \partial_t Q_3\right)}{W} \dif s
    \\
\intertext{We can now plug in the viscosity term}
    &
    = 2 \alpha_3 \mathrm{Re} \int \frac{Q_3^*}{W} \partial_s^2 Q_3 \dif s
    \\
\intertext{and integrate by parts}
    &
    = - 2 \alpha_3 \mathrm{Re} \int \partial_s \left(\frac{Q_3^*}{W}\right) \partial_s Q_3 \dif s.
\end{align}
The radial boundary term $|Q_3^* (\partial_s Q_3)/W|_0^R$ vanishes since $Q_3$ vanishes at either boundary.

The integrand now contains two $s$-derivatives, however, of two different functions $Q_3/W$ and $Q_3$, respectively. Therefore, we have no way to argue that the integrand is positive everywhere; in fact, the integrand may indeed take on negative values and this is what caused the spurious growth in our simulations. We can make the statement clearer by applying the product rule and arriving at
\begin{align}
    \frac{\dif E}{\dif t}
    &
    = - 2 \alpha_3 \int \frac{1}{W} \left| \partial_s Q_3 \right|^2 \dif s
      + \alpha_3 \int |Q_3|^2 \partial_s^2 \left( \frac{1}{W} \right) \dif s.
\end{align}
The first term always removes energy given that $W$ is not negative; however, the second term may add energy and it may outweigh the first term in case $1/W$ has a large curvature and hence a large second derivative.

While $W = e^{-2\mu} ( \epsilon + p)$ is a smooth function, it varies rapidly in the crust, where the energy density and the pressure vary over several orders of magnitude across a short distance. This steep change in the crust allows the two functions $Q_3/W$ and $Q_3$ to have slopes of opposite sign, this then leads to generation of energy in the crust which is propagated around the grid by the physical part of the evolution equations. Plain viscosity is, hence, able to feed energy into the system, in stark contrast to what it is supposed to do.

Let us now consider weighted artificial viscosity of the form $\partial_t Q_3 = \alpha_3 \partial_s \left( W \partial_s (Q_3/W) \right)$. Repeating the previous calculation, we find
\begin{align}
    \frac{\dif E}{\dif t}
    &
    = 2 \alpha_3 \mathrm{Re} \int \frac{Q_3^*}{W} \partial_s \left( W \partial_s (Q_3/W) \right) \dif s
    \\
\intertext{and integration by parts yields}
    &
    = - 2 \alpha_3 \mathrm{Re} \int W \left| \partial_s \left(\frac{Q_3}{W}\right) \right|^2 \dif s
    \\
    & \le 0.
\end{align}
With $W$ being positive by construction, the integral cannot be negative, implying that the weighted artificial viscosity can no longer generate energy in the system.

We have demonstrated that plain artificial viscosity is not guaranteed to remove energy from the system; instead, it may, counter-intuitively, feed the system and lead to spurious growing modes. The weighted artificial viscosity, however, is purely dissipative, and we have shown how an energy functional helps in constructing the appropriate weights for each perturbation variable: they are chosen according to the prefactors in the energy functional. We list the weights, that are implemented in the code in Tab.~\ref{tab:av_ko_weights}.

\begin{table}
    \centering
    \begin{tabular}{l|c|c|c|c}
        Variable & $Q_1$ & $Q_2$ & $Q_3$ & $Q_4$ \\
        \midrule
        Weight  & $W/g$ & $W/\gamma$ &  $W$  &  $W$ \\
    \end{tabular}
    \caption{The weights for each perturbation variable employed for weighted artificial viscosity and weighted Kreiss-Oliger dissipation.}
    \label{tab:av_ko_weights}
\end{table}

We comment on the precise form of the weighted artificial viscosity: First, the $W$ factor that sits ``between'' the two spatial derivatives is not strictly necessary for the weighted artificial viscosity to be purely dissipative; any positive function instead of $W$, even a constant, would serve the purpose. However, it can be shown that this particular choice ensures that the maximally allowed time step as per the CFL criterion remains unaffected. Additionally, placing $W$ there ensures that the strength of the viscosity term is roughly the same across the entire star. Second, we have omitted the volume term $V$ in the integrand as well as the factor $\dif r / \dif s$ to account for the change of variables. While this is a small inaccuracy, we observe no negative impact in our simulations. This is because these functions are only slowly varying in the crust, while the issue with the plain viscosity term rests on the very steep change of $W$ there.

\subsection{Kreiss-Oliger dissipation}

Weighted viscosity is purely dissipative, but as a second-order operator it also damps the physical oscillation modes. We, therefore, switch to fourth-order Kreiss-Oliger dissipation \cite{KreissOliger1973}, which also effectively suppresses the spurious high-frequency grid-scale oscillations that develop in our time evolution, but its impact on the physical modes is dramatically less dissipative. The recipe for plain Kreiss-Oliger dissipation would be to add a fourth-order term $-\alpha_i \partial_s^4 Q_i$ to each of the evolution equations. The minus sign ensures that the employed coefficients $\alpha_i$ are positive. However, adding such a term has precisely the same issues as the plain artificial viscosity and is prone to generating energy in the star's crust.

The remedy is the same: Employ weighted Kreiss-Oliger dissipation instead, which amounts to adding a term
\begin{align}
    - \alpha_i \partial_s^2 \left( w_i \partial_s^2(Q_i/w_i)\right)
\end{align}
to each evolution equation. The fact that plain dissipation may generate energy and its weighted version is purely dissipative can be shown in the same way as has been done above, just with two integrations by parts instead of one; the weights corresponding to the individual perturbation variables that are implemented in our time evolution code remain the same and are listed in Tab.~\ref{tab:av_ko_weights}.

In the code, we actually implement the Kreiss-Oliger dissipation as
\begin{equation}
    - \frac{\tilde{\alpha}_i}{16 \Delta t} \,
    \delta_s^2 \left[ w_i \, \delta_s^2 (Q_i/w_i) \right],
\end{equation}
where $\delta_s^2 f_j = f_{j+1} - 2 f_j + f_{j-1}$ are undivided differences ($j$ labels the grid points), and $\Delta t$ is the time step. The coefficient $\tilde{\alpha}_i$ is then dimensionless. In our simulations, we find that $\tilde{\alpha}_i \approx$ 0.2--0.5 for both the radial and polar directions suppress the growth of spurious grid-scale oscillations.

\subsection{Cancellation errors in the crust}

Switching from plain artificial viscosity to weighted Kreiss-Oliger dissipation as explained in the prior section removed the spurious growth from a large number of simulations, however, not from all. In particular, slowly rotating models kept suffering from spurious growth. As an example, let us consider a simulation of a star with axis ratio 0.99 with a resolution of 200x200; at the rotation axis, the surface then sits at grid point 198, i.e., the surface moves closer to the origin by two grid points when moving from the equator to the pole. It does so across 200 grid points; this implies that there will be several points where the star's actual surface is just a tiny bit away from the outermost interior point of the star. These grid cells then have a very low energy density. We will show in the following that the equation for $Q_3$ suffers from cancellation if its numerical implementation is done in its original form, cf. Eq.~\eqref{eq:q3_orig}.

Let us consider the equation for $Q_3$ again:
\begin{align}
    \partial_t Q_3
    & = - \partial_r Q_6
    - \left[
        e^{-2\mu+2\nu}\partial_r\nu
    \right] Q_1
    - \left[
        \partial_r\nu + 2\partial_r\mu
    \right] Q_6
\end{align}
In the non-rotating case, we have $Q_1 = e^{-2\nu} \delta \epsilon$ and $Q_6 = e^{-2\mu} \delta p$. The three individual terms carry the following meanings:
\begin{itemize}
    \item $-\partial_r Q_6$ is the pressure gradient,

    \item $-e^{-2\mu+2\nu}\partial_r\nu Q_1$ is the gravity on $\delta \epsilon$,

    \item $- \left[\partial_r\nu + 2\partial_r\mu \right] Q_6$ is the gravity on $\delta p$. The $2\partial_r \mu$ term simply compensates the factor of $e^{-2\mu}$ present in $Q_6$.
\end{itemize}
Using the variable $W = e^{-2\mu} ( \epsilon + p )$ from above, we can write the first term as
\begin{align}
    - \partial_r Q_6
    & = - W \partial_r \left( \frac{\delta p}{\epsilon + p} \right)
        - \frac{\delta p}{\epsilon + p} \partial_r W.
\end{align}
Keep in mind that we have $\Pi = \delta p / (\epsilon + p)$ and the first term here is already the right-hand side of Eq.~\eqref{eq:q3_compact}. The second term then has to be compensated for by the remaining two terms; this is indeed the case as we can combine them:
\begin{align}
    -e^{-2\mu+2\nu}\partial_r\nu Q_1 - \left[\partial_r\nu + 2\partial_r\mu \right] Q_6
    & = \frac{\delta p}{\epsilon + p} \partial_r W.
\end{align}
Analytically, the part of $-\partial_r Q_6$ proportional to $\partial_r W$ is cancelled exactly by the two gravity terms. Numerically, however, $\partial_r Q_6$ is obtained by finite differences, while the gravity terms are evaluated pointwise. As we have discussed above, $W$ varies steeply in the crust, resulting in a large truncation error. The analytic cancellation is therefore incomplete, and the small physical remainder $-W \partial_r \Pi$ is swamped, i.e., the equations assume a dramatically wrong pressure gradient.  The error is most severe in the grid cells that contain the least energy. This error feeds energy into a spurious mode located in the star's envelope whose frequency is roughly in the range of 10--20\,kHz.

In a rotating configuration, the equation for $Q_4$ suffers from a similar instability. Therefore, it is advisable to rewrite the evolution equations for $Q_3$ and $Q_4$. In order to do so, we introduce two further auxiliary quantities as follows:
\begin{align}
    S
    & := Q_2 - \Omega r \sin\theta Q_1,
    \\
    v^2
    & := e^{-2\nu+2\psi} r^2 \sin^2\theta (\Omega - \omega)^2,
\end{align}
where the latter is simply a short-hand notation aiming to declutter the final equations. Employing these variables, the complete set of evolution equations is

\onecolumngrid
\begin{align}
    \partial_{t} Q_1
    & = - \frac{i m}{r \sin\theta} Q_2 - \partial_{r} Q_3 - \frac{1}{r} \partial_{\theta} Q_4
    \nonumber\\
    & \qquad
    - \left[
        e^{-2\nu+2\psi} r^2 \sin^2\theta (\Omega - \omega) \partial_{r} \omega + \partial_{r} \psi + 2 \partial_{r} \mu + 3 \partial_{r} \nu + \frac{2}{r}
    \right] Q_3
    \nonumber\\
    & \qquad
    - \frac{1}{r} \left[
        e^{-2\nu+2\psi} r^2 \sin^2\theta (\Omega - \omega) \partial_{\theta} \omega + \partial_{\theta} \psi + 2 \partial_{\theta} \mu + 3 \partial_{\theta} \nu + \cot\theta
    \right] Q_4,
    \\
    \partial_t Q_2
    & =
    im \Omega^2 r\sin\theta Q_1 - 2im\Omega Q_2 - \Omega  r\sin\theta\partial_r Q_3 - \Omega  \sin\theta\partial_\theta Q_4
    \nonumber\\
    & \quad
    +  r\sin\theta \left[
        e^{-2\nu+2\mu}(\Omega-\omega)^2
        - \frac{e^{-2\psi+2\mu}}{r^2\sin^2\theta}
    \right] im Q_6
    \nonumber\\
    &\quad
    -  r\sin\theta \left[
        e^{-2\nu+2\psi}r^2\sin^2\theta(\Omega-\omega) \omega\partial_r\omega
        +\partial_r(\Omega-\omega)
        +(3\Omega-2\omega)\partial_r\psi
        +2\Omega\partial_r\mu
        +(\Omega+2\omega)\partial_r\nu
        +(2\Omega - \omega) \frac{2}{r}
    \right] Q_3
    \nonumber\\
    & \quad
    -  \sin\theta \left[
        e^{-2\nu+2\psi}r^2\sin^2\theta(\Omega-\omega) \omega \partial_\theta \omega
        + \partial_\theta(\Omega-\omega)
        +(3\Omega-2\omega)\partial_\theta\psi
        +2\Omega\partial_\theta\mu
        +(\Omega+2\omega)\partial_\theta\nu
        +(3\Omega-2\omega)\cot\theta
    \right] Q_4,
    \\
    \partial_t Q_3
    & =
    - i m \Omega Q_3
    - W \partial_r \Pi
    \nonumber\\
    &\quad
        - \frac{e^{-2\mu+2\psi} r \sin\theta}{1-v^2} \left[
        2 (\Omega - \omega) \left(\partial_r \nu - \partial_r \psi - \frac{1}{r}\right)
        + (1+v^2) \partial_r \omega
    \right] S
    \nonumber\\
    &\quad
    - \frac{1}{1-v^2} \left[
        2 v^2 \left( \partial_r \nu - \partial_r \psi - \frac{1}{r}\right)
        + (1 + v^2) e^{-2\nu+2\psi} r^2 \sin^2\theta (\Omega - \omega) \partial_r \omega
        \right] Q_6,
    \\
    \partial_t Q_4
    & =
    - i m \Omega Q_4
    -\frac{W}{r}\partial_\theta \Pi
    \nonumber\\
    &\quad
    - \frac{e^{-2\mu+2\psi} \sin\theta}{1-v^2} \left[
        2 (\Omega - \omega) \left(\partial_\theta \nu - \partial_\theta \psi - \cot\theta\right)
        + (1+v^2) \partial_\theta \omega
        \right] S
    \nonumber\\
    &\quad
    - \frac{1}{r(1-v^2)} \left[
        2v^2 \left(\partial_\theta \nu - \partial_\theta \psi - \cot\theta\right)
        + (1 + v^2) e^{-2\nu+2\psi} r^2 \sin^2\theta
            (\Omega - \omega) \partial_\theta \omega
        \right] Q_6.
\end{align}
The algebraic relation for $Q_6$ remains untouched
\begin{equation}
    Q_6
    = \frac{e^{-2\mu+2\nu}c_s^2}{1 - v^2 c_s^2}
    \left\{
        \left[
            1 + e^{-2\nu+2\psi} r^2\sin^2\theta (\Omega^2-\omega^2)
        \right] Q_1
        - 2e^{-2\nu+2\psi} r\sin\theta (\Omega-\omega) Q_2.
    \right\}
\end{equation}

\twocolumngrid
Note that this reformulation has been performed under the assumption of barotropic stars, i.e., using $\delta p = c_s^2 \delta \epsilon$; it does not carry over to stratified stars without further ado.

In our tests we find that this reformulation of the evolution system eliminates the remaining instabilities.

\subsection{Results in the Cowling approximation}
\label{ssec:results_cowling}

We now demonstrate the gain in stability from weighted viscosity, weighted Kreiss-Oliger dissipation and the reformulated fluid equations in comparison to the prior implementation. For this, we construct a neutron star with $\epsilon_c = 1.7 \times 10^{15}\unit{g}\unit{cm}^{-3}$ and axis ratio $\mathfrak{r} = 0.99$ based on the piecewise polytropic representation \cite{2009PhRvD..79l4032R} of the equation of state MPA1 \cite{1987PhLB..199..469M}. This equation of state produces rather small neutron stars, which are those that were particularly difficult to evolve with the original implementation.

\begin{figure}
    \centering
    \includegraphics[width=1\linewidth]{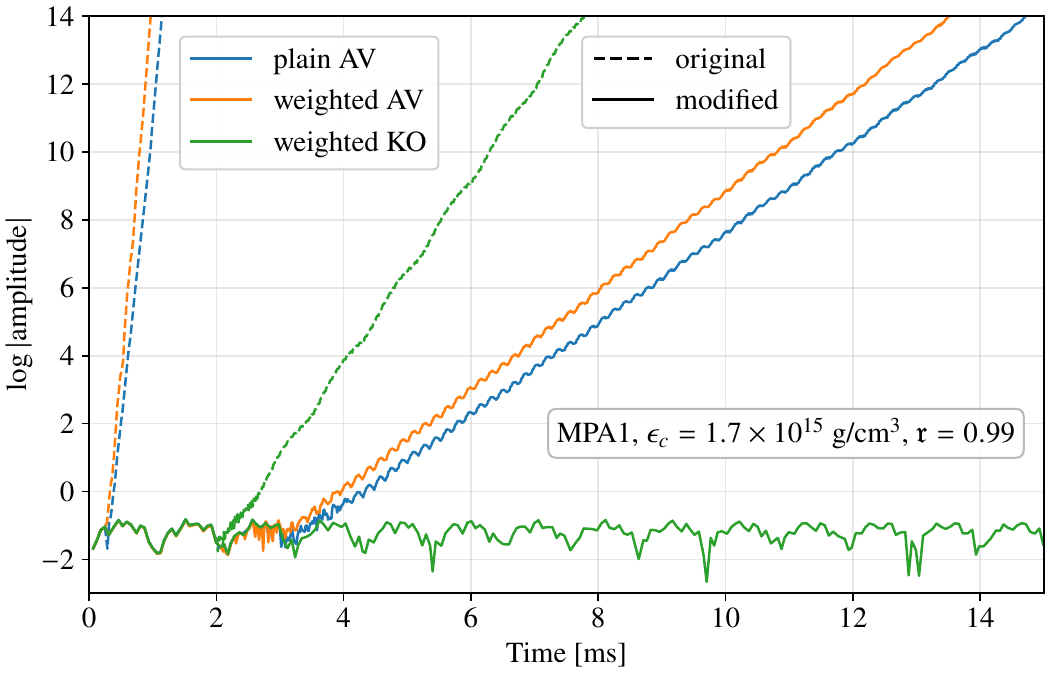}
    \caption{Envelopes of time signals of an MPA1 star with $\epsilon_c = 1.7 \times 10^{15}\unit{g}/\unit{cm}^3$ and $\mathfrak{r} = 0.99$. The different time signals are obtained by stabilising the evolution of the original and modified equation set with either plain AV, weighted AV or weighted KO. Here, the AV strength is $10^{-6}$.}
    \label{fig:mpa1-av1e-6}
\end{figure}

In Fig.~\ref{fig:mpa1-av1e-6}, we show a comparison of time signals obtained with different modifications to the original system ``active''; the strength of the artificial viscosity is $10^{-6}$. For clarity, we show only the envelopes of the oscillations. With plain AV and the original implementation, the simulation is essentially useless; the values blow up after less than $0.5\unit{ms}$. The modified system allows about $3\unit{ms}$ of clean evolution with plain AV; then, an exponentially growing mode swamps the evolution, even though the growth is less strong compared to the original system. In this case, switching to weighted AV does not help; the exponential growth sets in a bit earlier and is a bit stronger but is qualitatively the same. Replacing the AV by weighted KO improves both the original as well as the modified system considerably compared to either type of AV. In conjunction with the modified system, the weighted KO results in a completely stable simulation.

\begin{figure}
    \centering
    \includegraphics[width=1\linewidth]{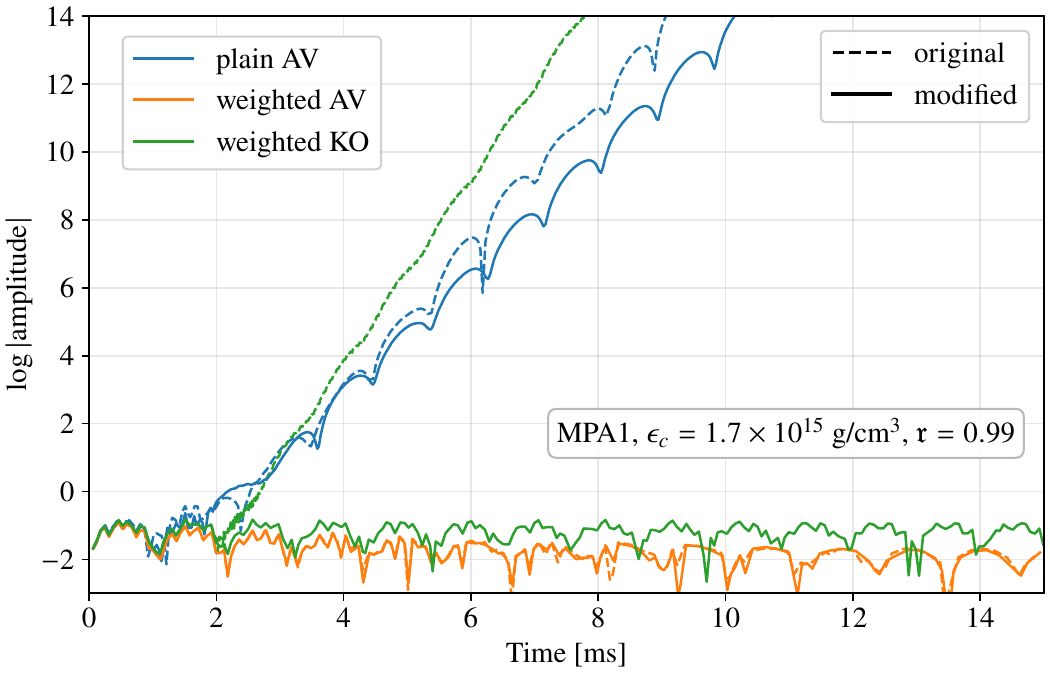}
    \caption{Same as Fig.~\ref{fig:mpa1-av1e-6}, but with AV strength of $10^{-5}$. The KO-stabilised time signals are identical.}
    \label{fig:mpa1-av1e-5}
\end{figure}

One could also attempt to remove the spurious oscillations by increasing the strength of the artificial viscosity; in Fig.~\ref{fig:mpa1-av1e-5}, we show the time signals as in Fig.~\ref{fig:mpa1-av1e-6} but with 10-fold AV, i.e., $10^{-5}$. The plain AV at this strength still results only in $\approx 2\unit{ms}$ of usable time signal; switching to the modified system of equations improves this only marginally. However, weighted AV immediately stabilises the time evolution and this also for the original system. The weighted KO has the same strength as before; hence, the corresponding envelopes are identical to those in Fig.~\ref{fig:mpa1-av1e-6}. Although weighted AV is clearly superior to plain AV, its signal is slightly damped compared with weighted KO. The observed damping, which to a small extent is also present with weighted KO, is merely due to the dissipative nature of AV and KO and is a numerical artefact.

\begin{figure}
    \centering
    \includegraphics[width=1\linewidth]{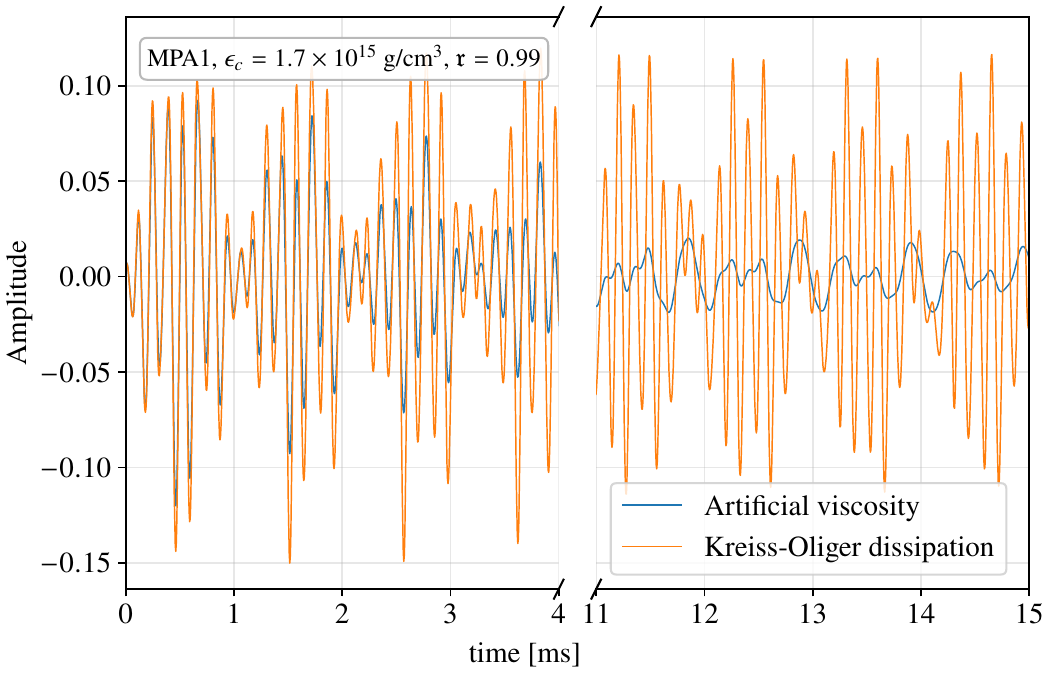}
    \caption{First $15\unit{ms}$ of the time signal of an MPA1 star with $\epsilon_c = 1.7\times 10^{15}\unit{g}/\unit{cm}^3$ and $\mathfrak{r} = 0.99$ using the modified hydrodynamical system. The evolution has been performed with weighted artificial viscosity and fourth-order weighted Kreiss-Oliger dissipation. We omit the interval $[4, 11]\unit{ms}$ for clarity: In the beginning, the time signals nearly coincide with AV exhibiting a stronger damping; the impact of this damping can be seen in the later time where the evolution is still stable but the overall amplitude is considerably reduced.}
    \label{fig:mpa1_evol_av_ko}
\end{figure}

\begin{figure}
    \centering
    \includegraphics[width=1\linewidth]{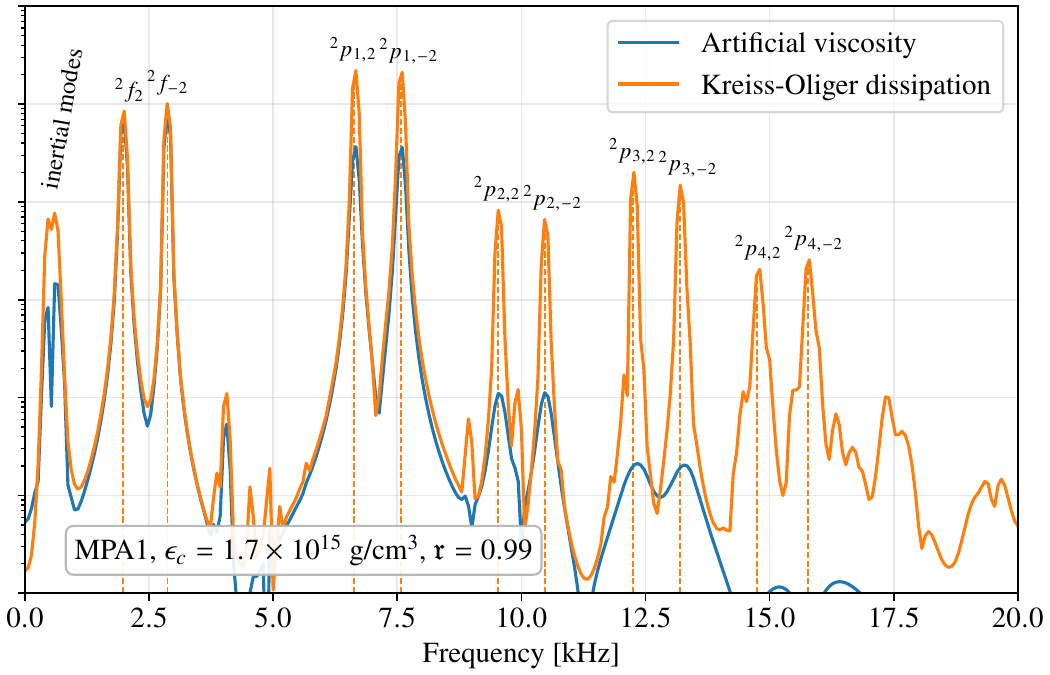}
    \caption{The PSD of the time signals shown in Fig.~\ref{fig:mpa1_evol_av_ko}. Both spectral densities show very clear peaks for the $f$- and $p_1$-mode. The time signal that has been stabilised by Kreiss-Oliger dissipation also clearly shows pairs of peaks of the $p_2$-, $p_3$, and $p_4$-mode; the stronger damping due to artificial viscosity is reflected in considerably smaller peaks for these modes and for the $p_3$-mode the peaks appear shifted to slightly higher frequencies.}
    \label{fig:mpa1_psd_av_ko}
\end{figure}

We show a comparison of the two stable time evolutions using the modified system of equations with weighted AV and KO in Fig.~\ref{fig:mpa1_evol_av_ko}. The considerably stronger spurious damping due to the second-order AV in contrast to the fourth-order KO is obvious. In the beginning, both time signals nearly coincide, with the AV-stabilised simulation exhibiting some damping. After about $11\unit{ms}$, the spurious damping has already considerably impacted the character of the time signal; the contained frequencies are obviously still the same, however, the composition in terms of the individual modes' amplitudes of the signal has been altered by the AV. This is also reflected in Fig.~\ref{fig:mpa1_psd_av_ko}, where we show the PSDs of these two time signals. The peaks in the Fourier spectrum are clearly at the same location, but the amplitude of the higher-order $p$-modes is considerably lower and their peaks are wider, indicating a much shorter damping time. It is also visible that the peaks of the higher-order $p$-modes experience a slight shift to higher frequencies in comparison to the KO-damped simulation.

The main focus of this demonstration is the stability of the time evolutions rather than the precise frequencies of the individual oscillation modes. However, as we are dealing with different artificial dissipation mechanisms that introduce spurious damping---in the Cowling approximation, there should be no damping at all, corresponding to infinite damping times---we analyse the damping times of the modes. In order to do so, we employ a self-written least-squares Prony analysis \cite{Prony1795, KumaresanTufts1982}. We have extended the GSL \cite{GSL2009} with a complex-valued singular-value decomposition as these are required for this method; the implementation was submitted to the GSL bug tracker \cite{Krueger2024a, Krueger2024b}. We list frequencies and apparent damping times of the $f$- and up to the first three $p$-modes in Tab.~\ref{tab:mpa1_f_tau}, where these can be identified. The simulation stabilised with weighted KO reveals by far the longest damping times. For the $f$-mode, it is of the order of $\approx 700\unit{ms}$, corresponding to roughly 40--50 times our typical simulation duration of $15\unit{ms}$. When stabilised with weighted AV of strength $10^{-5}$, we find a significantly shorter damping time of $37\unit{ms}$; it is indeed possible to stabilise the original system with plain AV, however, this results in a damping time of $\approx 8\unit{ms}$ and a frequency shift of up to 1.2\%. Higher order modes are naturally more impacted by dissipative mechanisms such as AV and KO which are intended to damp high-frequency grid-scale noise. These modes acquire shorter damping times in our simulations, but with weighted KO, they are still 30--100 times larger than those obtained with weighted AV. Furthermore, in the simulations stabilised with AV, not all $p$-modes that can be found in the KO run, can be reliably extracted there.

\begin{table}
\caption{\label{tab:mpa1_f_tau}Mode frequencies $\sigma$ and damping times $\tau$ obtained with the least-squares Prony method (model MPA1, $\epsilon_c = 1.7 \times 10^{15}\unit{g}/\unit{cm}^3$, $\mathfrak{r} = 0.99$). The modified system is evolved with weighted Kreiss--Oliger (KO) dissipation or weighted artificial viscosity (AV, strength $10^{-5}$), the original system with plain AV (strength $3 \times 10^{-5}$). The time signals and PSDs of the modified-system runs are shown in Figs.~\ref{fig:mpa1_evol_av_ko} and~\ref{fig:mpa1_psd_av_ko}. Dashes mark modes without a reliably extracted value.}
\begin{tabular}{c|D{.}{.}{2.4}D{.}{.}{3.0}|D{.}{.}{2.4}D{.}{.}{2.1}|D{.}{.}{2.4}D{.}{.}{2.1}}
\toprule
 & \multicolumn{4}{c|}{Modified system} & \multicolumn{2}{c}{Original system} \\
 & \multicolumn{2}{c|}{Weighted KO} & \multicolumn{2}{c|}{Weighted AV} & \multicolumn{2}{c}{Plain AV} \\
Mode & \multicolumn{1}{c}{$\sigma$ [kHz]} & \multicolumn{1}{c|}{$\tau$ [ms]} &
\multicolumn{1}{c}{$\sigma$ [kHz]} & \multicolumn{1}{c|}{$\tau$ [ms]} &
\multicolumn{1}{c}{$\sigma$ [kHz]} & \multicolumn{1}{c}{$\tau$ [ms]} \\
\midrule
${}^2 f_{2}$   &  1.9823 & 686 &  1.9823 & 37  & 1.9606 & 8.7 \\
${}^2 f_{-2}$   &  2.8721 & 774 &  2.8722 & 36  & 2.8511 & 8.6 \\
\midrule
${}^2 p_{1,2}$ &  6.6519 & 118 &  6.6523 & 3.5 & 6.5697 & 4.2 \\
${}^2 p_{1,-2}$ &  7.5773 & 213 &  7.5782 & 3.6 & 7.5029 & 3.7 \\
\midrule
${}^2 p_{2,2}$ &  9.5449 & 107 &  9.5503 & 1.0 & \multicolumn{1}{c}{---} & \multicolumn{1}{c}{---} \\
${}^2 p_{2,-2}$ & 10.4786 & 103 & 10.4832 & 1.0 & \multicolumn{1}{c}{---} & \multicolumn{1}{c}{---} \\
\midrule
${}^2 p_{3,2}$ & 12.2598 & 22  & \multicolumn{1}{c}{---} & \multicolumn{1}{c|}{---} & \multicolumn{1}{c}{---} & \multicolumn{1}{c}{---} \\
${}^2 p_{3,-2}$ & 13.2077 & 11  & \multicolumn{1}{c}{---} & \multicolumn{1}{c|}{---} & \multicolumn{1}{c}{---} & \multicolumn{1}{c}{---} \\
\bottomrule
\end{tabular}
\end{table}

We presented results only for one neutron star model; however, we find that employing the modified numerical implementation of the hydrodynamical time evolution equations, we are able to evolve virtually any neutron star model in a stable and only marginally damped way. This enables the also the extraction of higher-order modes with higher accuracy in the Cowling approximation. With the numerical issues that spoiled the hydrodynamics being under control, we can now move on to adding a dynamic spacetime.

\section{Stabilising the spacetime evolution}
\label{sec:gauge_freedom}

The extension of the equation set in the Cowling approximation to a fully dynamic spacetime considerably lengthens the resulting perturbation equations as we now have to solve ten additional wave equations for the metric perturbations as well (cf. Appendix of Paper~I). However, despite their length, they do not pose numerical complications like those that we encountered in the Cowling approximation. Instead, it is the nature of linearised General Relativity which brings further challenges that need to be addressed properly in order to achieve a stable, meaningful time evolution. In linearised General Relativity, there exists a gauge freedom which may be exploited in different ways. Paper~I employed the Hilbert gauge, in which the resulting time evolution equations turn out immediately in strongly hyperbolic form. The metric perturbations then have to satisfy gauge constraints which cannot be guaranteed numerically, and violations of these may grow. Moreover, the Hilbert gauge does not fix the gauge entirely, but instead permits residual gauge modes which spoiled numerous simulations; in particular those of heavier or more compact stars. We will address both issues in the following and explain how to mitigate them.

\subsection{Linearised Einstein equations}

As stated in Sec.~\ref{sec:formulation}, the starting point is the formulation in the Hilbert gauge, where it is advantageous to work with the trace-reversed metric perturbations $\phi_{\mu\nu}$. In terms of $\phi_{\mu\nu}$, the full, perturbed Einstein tensor takes the form
\begin{align}
    - 2 \delta G_{\mu\nu}
    & = \square \phi_{\mu\nu}
          + 2 R^\alpha{}_\mu{}^\beta{}_\nu \phi_{\alpha\beta}
          + R \phi_{\mu\nu}
    \nonumber \\
    & \quad
    - \left({R^\alpha}_{\mu} \phi_{\nu\alpha}
          + {R^\alpha}_{\nu} \phi_{\mu\alpha}\right)
          - g_{\mu\nu} R^{\alpha\beta} \phi_{\alpha\beta}
    \nonumber \\
    & \quad
          - \left( \nabla_\mu f_\nu + \nabla_\nu f_\mu - g_{\mu\nu} \nabla^\alpha f_\alpha \right),
          \label{eq:LinEinstein}
\end{align}
where we show explicitly how the gauge vector $f_\mu = \nabla^\nu \phi_{\mu\nu}$ appears. In the Hilbert gauge, the gauge vector is set to vanish, $f_\mu = 0$. The last three terms in the perturbed Einstein tensor would disappear; however, we left them explicit as they will be crucial for the subsequent discussion.

\subsection{Gauge violations and constraint damping}

It can be shown that the gauge vector $f_\mu$ is subject to the wave equation \cite{2020PhRvD.102f4026K}
\begin{align}
    \square f_\mu + R_\mu {}^\nu f_\nu = 0.
    \label{eq:wave_f}
\end{align}
If initial data are chosen such that $f_\mu = 0$ as well as $\partial_t f_\mu = 0$ on the initial time slice at $t = 0$, then the Hilbert gauge will remain fulfilled forever. However, numerical inaccuracies as well as the artificially introduced dissipation will always cause small violations of the gauge condition and these may potentially grow (depending on the background curvature encoded in $\square$ and $R_\mu {}^\nu$) and spoil the time evolution.

The idea to get the gauge violations under control is to introduce constraint damping; we follow the idea by Gundlach \etal~\cite{2005CQGra..22.3767G}. However, before we do so, we generalise our procedure to allow for a \emph{gauge source} $H_\mu$ in order to cover the damped gauge discussed in the subsequent section at the same time. With a gauge source present, the gauge condition now is $f_\mu = H_\mu$ (and the special case $H_\mu = 0$ is the Hilbert gauge). We then define the \emph{constraint}
\begin{align}
    C_\mu
    & := f_\mu - H_\mu,
\end{align}
and a solution to the Einstein equations then must fulfil $C_\mu = 0$.

We will then add a term to the evolution equations that is proportional to the constraint $C_\mu$. On a true solution the constraint vanishes and the physics is unaltered. However, the additional term changes the wave equation $\square C_\mu + R_\mu {}^\nu C_\nu = 0$ that the constraint obeys; if chosen correctly, the additional terms act as friction terms in the wave equation and damp any constraint violation away. In line with Ref.~\cite{2005CQGra..22.3767G}, we define a constraint damping term
\begin{align}
    D_{\mu\nu}
    & = \kappa_D \left( n_\mu C_\nu + n_\nu C_\mu \right),
\end{align}
where $n_\mu = - e^\nu \nabla_\mu t = (-e^\nu, 0, 0, 0)$ is the unit normal to constant time slices (and $n^\mu = e^{-\nu} (1, 0, 0, \omega)$). The wave equation that the constraint fulfils then is
\begin{align}
    \square C_\mu + R_\mu {}^\nu C_\nu
    & = 2\kappa_D \nabla^\nu \left(
        n_\nu C_\mu + n_\mu C_\nu
    \right).
\end{align}
We note that the identical equation holds if we imposed the Hilbert gauge $H_\mu = 0$. $\kappa_D$ is a parameter that allows us to steer the strength of the constraint damping; in our simulations we find that $\kappa_D \approx $0.1--0.2 is sufficient to damp away potential gauge violations. Furthermore, a spatially varying $\kappa_D$ will add a term $(\nabla^\nu \kappa_D)(n_\nu C_\mu + n_\mu C_\nu)$ which does not contain a derivative of $C_\mu$ and hence does not change the character of the equation.

\subsection{Residual gauge modes}

Let us now consider an arbitrary, infinitesimal coordinate change $x^\mu \rightarrow \hat{x}^\mu = x^\mu - \xi^\mu$ to the hat coordinate system; subsequently, each tensor then changes by its Lie derivative along $\xi$ and that change is absorbed in the perturbations. In particular, we have
\begin{align}
    h_{\mu\nu} \rightarrow \hat{h}_{\mu\nu} 
    & = h_{\mu\nu} + \mathcal{L}_\xi g_{\mu\nu}
    \\
    & = h_{\mu\nu} + \nabla_\mu \xi_\nu + \nabla_\nu \xi_\mu,
\end{align}
for the transformation of the metric (perturbations). Obviously, the quantities that live in the hat coordinate system are also a solution to the perturbation equations as a change of coordinates does not change the physics. More importantly, as we are working in a linearised theory, the changes to the quantities themselves, i.e., $\mathcal{L}_\xi g_{\mu\nu}$ in case of the metric, are solutions of the perturbation equations, too.

We will now work out the modification to the gauge vector $f_\mu$ under the coordinate transformation. First, the trace-reversed metric perturbation transforms as
\begin{align}
    \phi_{\mu\nu}
    & \rightarrow \hat{\phi}_{\mu\nu} = \phi_{\mu\nu} + \nabla_\mu \xi_\nu + \nabla_\nu \xi_\mu - g_{\mu\nu} \nabla^\alpha \xi_\alpha.
\end{align}
Subsequently, the gauge vector being the divergence of $\phi_{\mu\nu}$ transforms as
\begin{align}
    f_\mu
    & \rightarrow \hat{f}_\mu = f_\mu + \square \xi_\mu + R_\mu {}^\nu \xi_\nu,
\end{align}
where we have combined the commutator of covariant derivatives into the Ricci tensor. Crucially, any coordinate transformation $\xi^\mu$ that fulfils the wave equation
\begin{align}
    \square \xi_\mu + R_\mu {}^\nu \xi_\nu = 0
    \label{eq:wave_xi}
\end{align}
leaves the gauge vector $f_\mu$ entirely unchanged.

In the Hilbert gauge, $f_\mu = 0$, any such coordinate transformation $\xi^\mu$ that fulfils the wave equation~Eq.~\eqref{eq:wave_xi} transforms a gauge-fulfilling solution of the Einstein equations into another one; these are \emph{residual gauge modes}, which carry no physics but cannot be distinguished by the code from physical perturbations. These solutions always exist since the Hilbert gauge does not remove the entire gauge freedom; whether these gauge modes are growing or not depends on the background curvature (as in the case of gauge violations).

In order to remove these gauge modes, we follow the idea by Szil{\'a}gyi \etal~\cite{2009PhRvD..80l4010S} and introduce the gauge source $H_\mu = \kappa_G n^\nu h_{\mu\nu}$ and demand $f_\mu = H_\mu$ instead of the Hilbert gauge. Under a coordinate transformation $\xi^\mu$, the gauge source is shifted by $\kappa_G n^\nu (\nabla_\mu \xi_\nu + \nabla_\nu \xi_\mu)$, which means that the constraint $C_\mu$ is unaltered only by such coordinate transformations that obey
\begin{align}
    \square \xi_\mu + R_\mu {}^\nu \xi_\nu
    & = \kappa_G n^\nu (\nabla_\mu \xi_\nu + \nabla_\nu \xi_\mu).
\end{align}
The new terms on the right-hand side act as friction terms and permit only damped solutions for $\xi^\mu$. We can use the parameter $\kappa_G$ to set the strength of the friction terms and we find in our simulations that a value of $\kappa_G \approx 0.2$ is a good choice to remove the residual gauge modes and yield a stable simulation.

\subsection{Tapered constraint damping and damped gauge}

We have discussed how to damp away constraint violations, parametrised by $\kappa_D$, and introduced a damped gauge, parametrised by $\kappa_G$. While these two modifications to our evolution equations are crucial for an unspoiled time evolution, they lead to another instability in the exterior of the star. With these two parameters being spatially independent constants, we observe a non-oscillatory growth at $r > 25 r_e$, which we do not observe when constraint damping and the damped gauge are turned off.

The residual gauge modes that we observe live in the regions of strong gravity, i.e., at the star's location and its immediate vicinity. Far away from the star, there is no gauge mode to damp and no constraint violation to worry about and switching both off is safe. Therefore, we introduce a radial tapering of the constraint damping like
\begin{align}
    \kappa_X(r)
    & = \frac{\kappa_X}{1 + \left( r/(r_0 R) \right)^4},
    \label{eq:kappa_taper}
\end{align}
where $r_0$ steers the distance from the star at which the constraint damping is tapered. We apply an identical radial dependence to the damped gauge parameter $\kappa_G$. In our simulations, we find that $r_0 = 10$ is a reliable value to suppress the spurious growth far away from the star due to the constraint damping and the damped gauge.

\subsection{Results with a dynamic spacetime}

\begin{figure}
    \centering
    \includegraphics[width=1\linewidth]{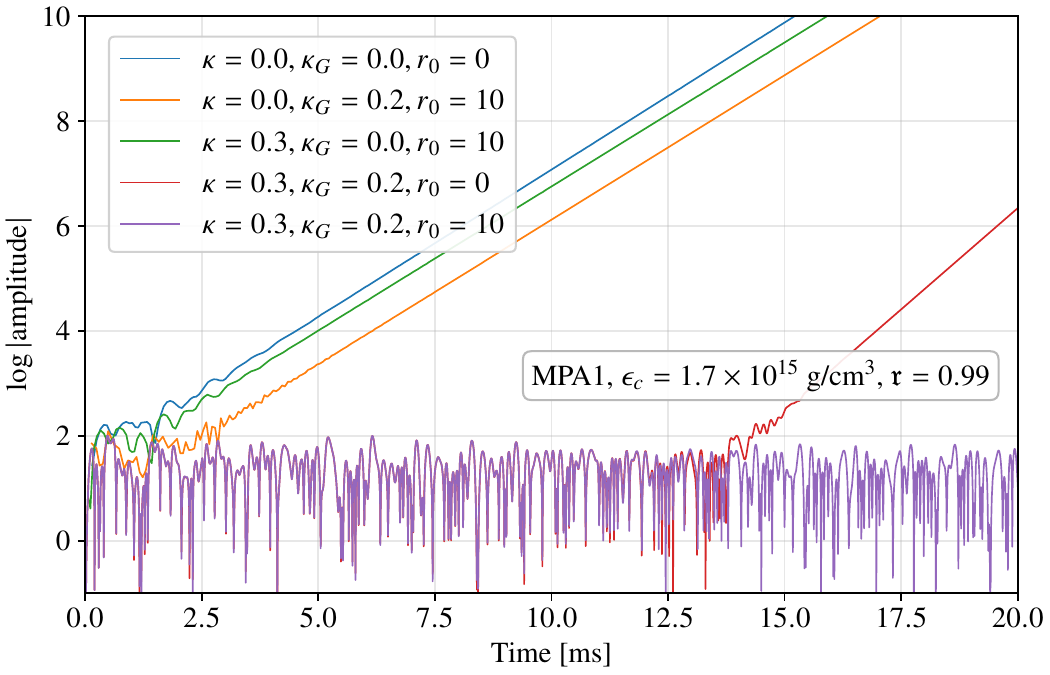}
    \caption{Time signals of the MPA1 star with $\epsilon_c = 1.7 \times 10^{15}\unit{g}/\unit{cm}^3$ and $\mathfrak{r} = 0.99$; for the fast growing signals, we show only their envelope in order to not clutter the graph. It is apparent that both constraint damping ($\kappa_D$) as well as the damped gauge ($\kappa_G$) are required to eliminate non-physical modes from the system. Without tapering those off with $r_0 = 10$, yet another exponential growth swamps the simulation from $\approx 13\unit{ms}$. The hydrodynamics involved is the modified equation set with weighted KO.}
    \label{fig:mpa1-fullgr-cmp}
\end{figure}

To demonstrate the impact of the individual mitigations, we employ, as in the Cowling case, cf.~Sec.~\ref{ssec:results_cowling}, the MPA1 model with $\epsilon_c = 1.7 \times 10^{15}\unit{g}/\unit{cm}^3$ and $\mathfrak{r} = 0.99$. The equation of state MPA1 generates rather compact models for which we observe growing residual gauge modes in the majority of cases; even for an axis ratio of $\mathfrak{r} = 0.99$, the growth quickly swamps the time signal rendering it useless. In Fig.~\ref{fig:mpa1-fullgr-cmp}, we show the time evolution (or just their envelopes) for this model, with the individual parameters turned on or off for comparison.

With no constraint damping ($\kappa_D = 0$) and no damped gauge ($\kappa_G = 0$), the simulation starts growing exponentially nearly immediately; a reliable frequency extraction is impossible. The exponential growth is stronger the faster the star rotates. Activating only one of the two mechanisms slightly delays the onset of the non-physical growth but leaves its growth rate unchanged; only when we activate both friction mechanisms are we able to evolve the star stably for about $\approx 13\unit{ms}$. This suggests that both a constraint violating mode as well as a residual gauge mode are growing in the system. This makes sense as both the constraint $C_\mu$ and the coordinate transformation $\xi^\mu$ obey the same wave equation, cf.~\cref{eq:wave_f,eq:wave_xi}, when $\kappa_D = \kappa_G = 0$. Activating both mechanisms is crucial for a physically meaningful time evolution. However, at about $\approx 13\unit{ms}$, we observe yet another instability, which stems from the constraint damping and the damped gauge as it does not exist without them. We mitigate this instability by tapering off both friction mechanisms as per Eq.~\ref{eq:kappa_taper} with $r_0 = 10$.

\begin{figure}
    \centering
    \includegraphics[width=1\linewidth]{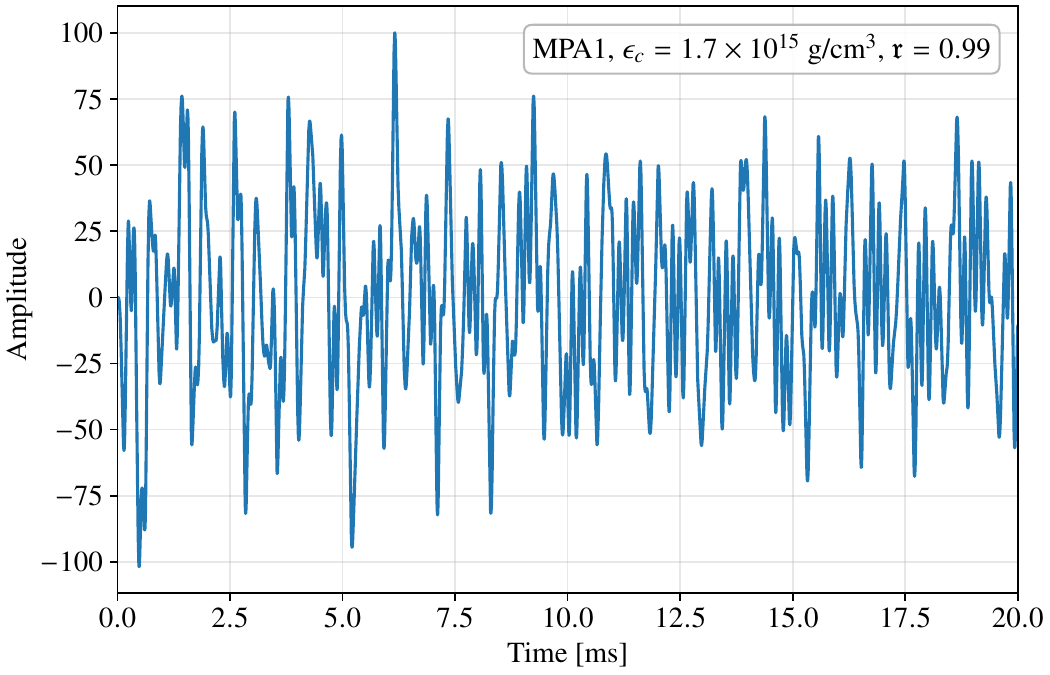}
    \caption{Time signal of a full general relativistic time evolution of the slowly rotating MPA1 star with $\epsilon_c = 1.7 \times 10^{15} \unit{g}/\unit{cm}^3$ and $\mathfrak{r} = 0.99$. The hydrodynamics employs the modified equation set including weighted KO, the spacetime evolution is with activated constraint damping, damped gauge, and a tapering of these.}
    \label{fig:mpa1_1.7_099_evol_fullgr}
\end{figure}

\begin{figure}
    \centering
    \includegraphics[width=1\linewidth]{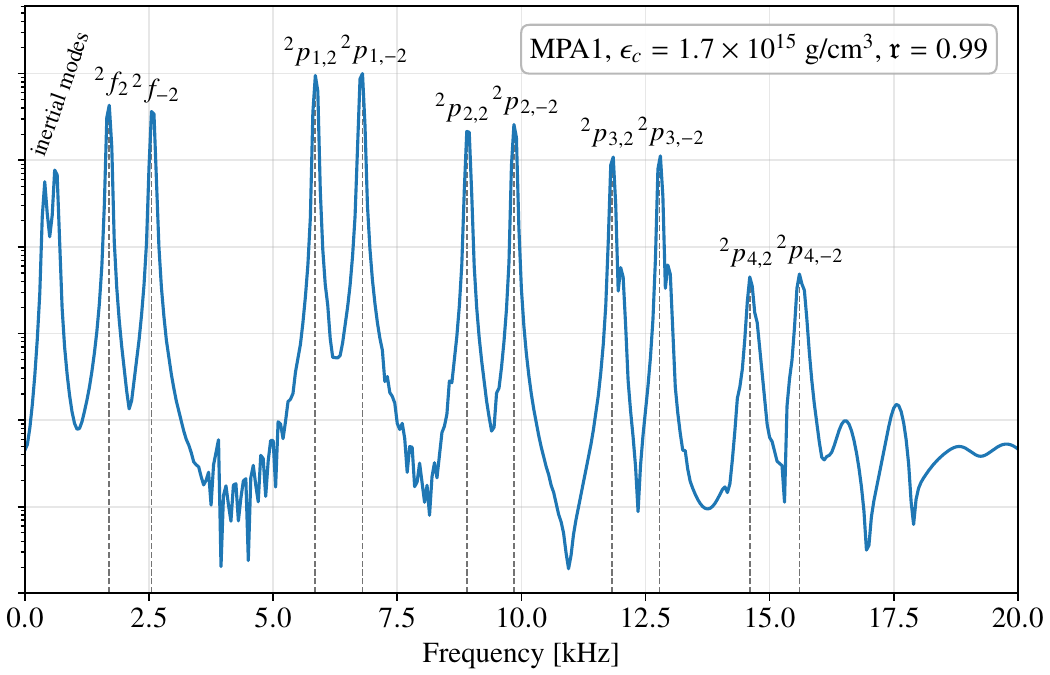}
    \caption{PSD of the time signal shown in Fig.~\ref{fig:mpa1_1.7_099_evol_fullgr}. The Zeeman-like splitting of the $f$-mode and the first four $p$-modes is clearly visible; the peaks are clear and narrow and are labelled accordingly. At low frequencies, inertial modes appear in the spectrum.}
    \label{fig:mpa1_1.7_099_psd_fullgr}
\end{figure}

\begin{table}
    \caption{Mode frequencies $\sigma$ and damping times $\tau$ determined from the time signal shown in Fig.~\ref{fig:mpa1_1.7_099_evol_fullgr}; negative damping times mean growth. The $p_1$- and $p_2$-mode are slowly growing, which is unphysical; however, the growth times are large enough that they do not negatively impact the time signal. See the main text for further discussion.}
    \label{tab:mpa1_ppa_f_tau}
    \begin{tabular}{c|D{.}{.}{2.4}D{.}{.}{4.1}}
    \toprule
    Mode & \multicolumn{1}{c}{$\sigma$ [kHz]} & \multicolumn{1}{c}{$\tau$ [ms]} \\
    \midrule
    ${}^2 f_{2}$    &  1.6868 &   51.0 \\
    ${}^2 f_{-2}$   &  2.5720 &   27.2 \\
    \midrule
    ${}^2 p_{1,2}$  &  5.8582 &  -57.0 \\
    ${}^2 p_{1,-2}$ &  6.7787 &  -65.6 \\
    \midrule
    ${}^2 p_{2,2}$  &  8.9221 & -230   \\
    ${}^2 p_{2,-2}$ &  9.8601 & -530   \\
    \midrule
    ${}^2 p_{3,2}$  & 11.830  &   38.5 \\
    ${}^2 p_{3,-2}$ & 12.785  &   44.3 \\
    \midrule
    ${}^2 p_{4,2}$  & 14.622  &    3   \\
    ${}^2 p_{4,-2}$ & 15.600  &    3   \\
    \bottomrule
    \end{tabular}
\end{table}

With all these ingredients, we achieve a stable time evolution of the system. We show its $20\unit{ms}$ long time signal in Fig.~\ref{fig:mpa1_1.7_099_evol_fullgr}. The corresponding power spectral density is shown in Fig.~\ref{fig:mpa1_1.7_099_psd_fullgr}; we observe a clean spectrum and are easily able to identify the $f$-mode as well as the first four $p$-modes; in the low-frequency regime, the PSD also resolves two inertial modes.

As in Sec.~\ref{ssec:results_cowling}, we analyse the time signal with our least-squares Prony method; the frequencies and damping times of the $f$- and $p$-modes obtained from the simulation with resolution $3120 \times 100$ are listed in Tab.~\ref{tab:mpa1_ppa_f_tau}, where negative damping times indicate growth. In full general relativity, we have physical damping due to emission of gravitational waves in addition to the artificial damping of Kreiss-Oliger dissipation; however, the damping times of $p$-modes are of the order of seconds or longer \cite{1969ApJ...158....1T} and we cannot expect to extract accurate damping times for these modes from only $20\unit{ms}$ of evolution time, even if we did not use artificial dissipation. For the $p_1$- and $p_2$-mode, we obtain a slow growth instead which is unphysical; we suspect that this originates in the approximate treatment of the precise stellar surface, which cuts diagonally through our grid. This is consistent with the sensitivity of the damping times to the grid resolution. For this particular model, we performed some simulations at a series of increasing radial resolutions and find that the obtained magnitudes of the damping times grow with the grid resolution; in particular the $p_1$- and $p_2$-mode also appear to approach an effectively undamped result (in terms of our short simulation time) and the growth slowly diminishes.

\section{Summary of modifications to the evolution equations}
\label{sec:eq_summary}

In the previous sections, we have discussed several modifications to the evolution equations that have initially been implemented in Paper~I. That implementation allowed us to accurately evolve perturbations of a large number of neutron star models; however, there was an almost equally large number of neutron star models for which the simulation was swamped by spurious exponential growth which prevented a reliable mode extraction, both in the Cowling approximation and in full general relativistic simulations. Due to the fairly strong spurious growth, it was simple to distinguish a ``good'' simulation from a spoiled one and the hitherto extracted mode frequencies can safely be considered accurate.

We have identified the various sources that led to spurious growth and detailed their origin as well as a remedy. For the sake of clarity, we summarise the different modifications here.
\begin{enumerate}
    \item We showed that plain artificial viscosity may be a very strong source of energy in the star's crust. Replacing it with weighted artificial viscosity, with weights $w_i$ derived from a conserved energy functional, stabilises the majority of simulations.

    \item We also chose to swap artificial viscosity of second order in favour of fourth-order Kreiss-Oliger dissipation, also with weights $w_i$. While this change is not crucial for stability, provided the weighted viscosity is sufficiently strong, it removes a substantial part of the spurious damping that comes with second-order artificial viscosity.

    \item We reformulate the evolution equations for $Q_3$ and $Q_4$ in terms of the perturbation variable $\Pi$; the original formulation suffered from a severe cancellation in the crust, which resulted in the presence of spurious growing modes.

    \item In full general relativity, a gauge condition needs to be fulfilled during the evolution; however, numerical errors inevitably source deviations from this condition which may grow over time. We introduce constraint damping to the equations whose strength can be adjusted by the parameter $\kappa_D$.

    \item The Hilbert gauge does not fully exhaust the gauge freedom and leaves space for residual gauge modes. We replace the Hilbert gauge by $f_\mu = H_\mu$ with a gauge source $H_\mu$ proportional to $\kappa_G$, which damps the non-physical gauge modes away.

    \item The constraint damping and damped gauge cause another instability in the exterior of the star. By switching both damping mechanisms off far from the star, this instability can be prevented.
\end{enumerate}

\subsection{Summary of the perturbation equations}

We give a brief summary of the final perturbation equations. 

\subsubsection{Hydrodynamics}

The fluid perturbations are described by the perturbed law of conservation of energy-momentum,
\begin{align}
    \delta\left(\nabla_\nu T^{\mu\nu}\right)
    & = 0,
    \\
\intertext{where the equations for $Q_3$ and $Q_4$ are used in the reformulated form of Sec.~\ref{sec:num_errors}. Weighted Kreiss-Oliger dissipation is added to each evolution equation as}
    \partial_t Q_i = [\ldots]
    & -\alpha_{s,i} \partial_s^2\left( w_i \partial_s^2(Q_i/w_i)\right)
    \nonumber\\
    & - \alpha_{u,i} \partial_u^2\left( w_i \partial_u^2(Q_i/w_i)\right),
\end{align}
where $[\ldots]$ denotes the physical terms, and $s$ and $u$ are the radial and polar grid coordinates, respectively.
The weights $w_i$ are listed in Tab.~\ref{tab:av_ko_weights}.

\subsubsection{Spacetime}

The metric perturbations obey
\begin{equation}
    \delta G_{\mu\nu}
    + \kappa_D \left( n_\mu C_\nu + n_\nu C_\mu \right)
    = 8 \pi \, \delta T_{\mu\nu},
\end{equation}
where $C_\mu = f_\mu - H_\mu$ is the constraint and $H_\mu = \kappa_G n^\nu h_{\mu\nu}$ the gauge source. $\delta G_{\mu\nu}$ denotes the full perturbed Einstein tensor as given in Eq.~\eqref{eq:LinEinstein}, into which the gauge condition $f_\mu = H_\mu$ must be substituted. Both $\kappa_D$ and $\kappa_G$ are tapered radially according to Eq.~\eqref{eq:kappa_taper}. Additionally, each spacetime variable $\mcX$ is supplemented with unweighted dissipation,
\begin{equation}
    \partial_t \mcX = [\ldots]
    - \alpha_{s,\mcX} \, \partial_s^4 \mcX
    - \alpha_{u,\mcX} \, \partial_u^4 \mcX.
\end{equation}

The free parameters that can be used to control the strength of the different damping mechanisms are the dissipation weights $\alpha_{s}$, $\alpha_{u}$ for both hydrodynamics and spacetime, the damping parameters $\kappa_D$ and $\kappa_G$ and the tapering distance $r_0$. The coefficients of the full equations are described in App.~\ref{app:coeff}.

\section{Validation}
\label{sec:results}

\subsection{Comparison to previous results}

We continue with a comparison of the present code with its previous implementation. The new extensions of the code merely address its numerical stability and the proper treatment of gauge violations and residual gauge modes; neither of these were a problem for the BU sequence, which has often been employed as a test sequence when working on neutron star oscillations \cite{2004MNRAS.352.1089S, 2008PhRvD..78f4063G, 2006MNRAS.368.1609D, 2008PhRvD..77l4019K}. This sequence is based on a simple polytropic equation of state with $N=1$, $K=100$ and a central density of $\epsilon_c = 0.891 \times 10^{15}\unit{g}/\unit{cm}^3$; the non-rotating star has a mass of $M = 1.400 M_\odot$ and $R_e = 14.19\unit{km}$. Along the sequence, the axis ratio is lowered in steps of $0.05$ until the Kepler limit is reached; close to the Kepler limit, we introduce models with additional axis ratios outside this constant stepping.

\begin{table}
    \caption{\label{tab:cmp_BU}Comparison of the $f$-mode frequencies (in kHz) obtained with the prior implementation in Paper~I and the present code for the entire BU sequence. The results agree very well with only a few Hz difference.}
\begin{tabular}{ld{3.3}d{3.3}cd{3.3}d{3.3}}    \toprule
     & & \multicolumn{2}{c}{Previous Code} & \multicolumn{2}{c}{Present Code} \\
    \cmidrule(lr){3-4} \cmidrule(lr){5-6}
    Model & \mc{$r_p/r_e$} & \mc{$\sigma({}^2f_2)$} & $\sigma({}^2f_{-2})$ & \mc{$\sigma({}^2f_2)$} & \mc{$\sigma({}^2f_{-2})$} \\
    \midrule
    BU0  & 1.00  & 1.578     & $1.578$ & 1.573    & 1.573 \\
    BU1  & 0.95  & 1.079     & $1.942$ & 1.076    & 1.940 \\
    BU2  & 0.90  & 0.836     & $2.054$ & 0.832    & 2.047 \\
    BU3  & 0.85  & 0.636     & $2.118$ & 0.631    & 2.113 \\
    BU4  & 0.80  & 0.456     & $2.155$ & 0.452    & 2.155 \\
    BU5  & 0.75  & 0.293     & $2.172$ & 0.292    & 2.169 \\
    BU6  & 0.70  & 0.146     & $2.182$ & 0.146    & 2.176 \\
    BU7  & 0.65  & 0.011     & $2.188$ & 0.009    & 2.182 \\
    BU8  & 0.60  & -0.104    & $2.199$ & -0.101   & 2.192 \\
    BU8a & 0.59  & -0.124    & $2.200$ & -0.114   & 2.193 \\
    BU9  & 0.58  & -0.138    & $2.201$ & -0.130   & 2.194 \\
    BUK  & 0.576 & -0.140    & $2.201$ & -0.136   & 2.193 \\
    \bottomrule
\end{tabular}
\end{table}

For comparison, we evolve the same models as in Paper~I at the same grid resolution of $3125 \times 50$ points and extract the $f$-mode frequencies of both the stable and the potentially unstable branch. Along the entire sequence, the frequencies are essentially the same with deviations of only a few Hz. We list the frequencies side-by-side in Tab.~\ref{tab:cmp_BU}. We attribute the small discrepancy largely to the different dissipation mechanism employed; while the previous code used the stronger, second-order dissipation stencil, the present implementation uses weighted fourth-order dissipation. The impact of the reformulated fluid equations should be minor as the crust of a polytrope with $N=1$ exhibits a less steep change of $\epsilon$ and $p$, and gauge violations or residual gauge modes have not been an issue for this sequence anyway.

\subsection{Convergence test}
\label{ssec:convergence_test}

We present a convergence test for both branches of the $f$- and $p_1$-mode of a rotating star based on the generalised piecewise polytropic approximation \cite{2020PhRvD.102h3027O} of MPA1; we opt for this parametrisation over the often employed piecewise polytropic approximation as the generalised version ensures a continuous sound speed across the star. A discontinuous sound speed as present in the piecewise polytropic approximation negatively impacts the convergence; this is relevant in our case as our reformulated hydrodynamical equations for $Q_3$ and $Q_4$ now differentiate $\Pi = Q_6 / W$, whereby a derivative stencil for $\partial_r \Pi$ straddling a kink in the background quantities will contain information from both sides of the kink. In the original formulation, the background entered the equations only pointwise.

We choose a central density of $\epsilon_c = 1.7 \times 10^{15}\unit{g}/\unit{cm}^3$ and an axis ratio of $\mathfrak{r} = 0.95$, resulting in a star with $M = 2.472\,M_\odot$ and $R = 11.87\unit{km}$, rotating at $\Omega/(2\pi) = 646\unit{Hz}$. This is a neutron star model that features a particularly steep crust, posing issues for the original hydrodynamical equations as well as the previously used plain artificial viscosity, and also possesses strongly growing gauge modes; all these prevented a successful time evolution earlier, but such evolutions are now possible with high accuracy.

\begin{table}
  \centering
  \caption{Frequencies (in kHz) of both branches of the quadrupolar $f$- and $p_1$-modes of a rotating neutron star with axis ratio $\mathfrak{r} = 0.95$ for different grid resolutions. The neutron star is constructed using the generalised piecewise polytropic approximation to the MPA1 equation of state and has $\epsilon_c = 1.7 \times 10^{15}\unit{g}/\unit{cm}^3$.}
  \label{tab:mpa1_gppa_convergence}
  \begin{tabular}{ccccc}
    \toprule
    $N_r \times N_\theta$ & $\sigma({}^2 f_2)$ & $\sigma({}^2 f_{-2})$ & $\sigma({}^2 p_{1,2})$ & $\sigma({}^2 p_{1,-2})$ \\
    \midrule
    $781 \times 51$  & 1.081 & 3.057 & 5.100 & 7.174 \\
    $976 \times 51$  & 1.031 & 3.024 & 5.081 & 7.157 \\
    $1171 \times 51$ & 1.051 & 3.040 & 5.098 & 7.170 \\
    $1366 \times 51$ & 1.044 & 3.035 & 5.094 & 7.167 \\
    $1561 \times 51$ & 1.043 & 3.035 & 5.094 & 7.166 \\
    $2341 \times 51$ & 1.044 & 3.035 & 5.094 & 7.167 \\
    $3121 \times 51$ & 1.044 & 3.036 & 5.095 & 7.167 \\
    \bottomrule
  \end{tabular}
\end{table}

We evolve this particular model on a series of grids with varying radial resolution. We have also changed the polar resolution to use 26, 51, 76, and 101 grid points, but this impacted the mode frequencies by at most $1\,$Hz; this is negligible and we do not consider these results separately and show only the extracted frequencies for a polar resolution of $N_\theta = 51$ in Tab.~\ref{tab:mpa1_gppa_convergence}. The grid always extends to about 100 star radii and roughly $5.7\%$ of the radial points are inside the star at the equatorial plane. We observe a clear convergence of the frequencies with increasing resolution. From about 1500 radial points, the frequencies of the $f$- and $p_1$-mode have converged to a stable value. In rotating stars, the surface cuts diagonally through the grid which may cause a first order error in the boundary conditions; we attribute the change of $1\,$Hz between the highest three resolutions to this slight inaccuracy.

\section{Summary and discussion}
\label{sec:discussion}

The time evolution equations for perturbations on rotating neutron stars presented in Paper~I posed difficulties with a number of neutron star models; the time evolution was sometimes swamped by spurious, exponentially growing modes that prevented a reliable frequency extraction. We propose a number of modifications to these perturbation equations in order to achieve a stable time evolution.

We identify a truncation error in the hydrodynamical part of the evolution equations and reformulate them to eliminate the source of error. Furthermore, we employ an energy functional for the problem in the Cowling approximation and show that the plain artificial viscosity, which is required to damp away spurious grid-scale oscillations, may be a strong source of energy in the crust and feed spurious oscillations. By introducing weighted artificial viscosity, we are able to show that the new operator is purely dissipative. These two changes successfully stabilise the time evolution in the Cowling approximation. Additionally, we replace the weighted artificial viscosity by weighted, fourth-order Kreiss-Oliger dissipation which removes the majority of spurious damping on the physical modes, too. The resulting time evolutions now feature $f$-modes that are nearly undamped and only higher-order modes experience a stronger, artificial damping.

In Paper~I, the perturbation equations for the spacetime were formulated in the Hilbert gauge in order to arrive at a strongly hyperbolic system. We replace the Hilbert gauge by a damped gauge and additionally introduce constraint damping in order to eliminate non-physical gauge modes that spoiled the time evolutions for heavier or more compact stellar models. These modifications allow also stable time evolutions in full general relativity for virtually all neutron star models that we constructed.

To demonstrate the success of our modifications to the perturbation equations, we present simulations performed with the modified equations and compare them to simulations performed with the prior implementation, both in the Cowling approximation and with a fully dynamic spacetime. From the simulations in the Cowling approximation, we extract the frequencies and damping times of the $f$-mode and the first three $p$-modes using a self-implemented least-squares Prony method, quantities that were inaccessible before. The data show that the fourth-order Kreiss-Oliger dissipation substantially reduces the artificial damping compared to second-order artificial viscosity.

For validation of the code, we simulate the entire BU sequence and extract frequencies that are in excellent agreement with the prior study. We also run a successful convergence test on a rotating neutron star model for which a mode extraction was impossible before due to gauge modes; this model is based on a generalised piecewise polytrope which, by construction, features a continuous sound speed throughout the star and hence does not introduce additional complications with the convergence test.

The present scheme hence opens the way to systematic studies of the oscillations of massive and rapidly rotating neutron stars.

\begin{acknowledgments}
Claude Code assisted in identifying the numerical instabilities in the hydrodynamical equations and in checking the implementation of the modifications to the spacetime equations. The authors acknowledge support by the High Performance and Cloud Computing Group at the Zentrum für Datenverarbeitung of the University of Tübingen, the state of Baden-Württemberg through bwHPC and the German Research Foundation (DFG) for funding under ``Project number 455787709'' (bwForCluster BinAC 2).
\end{acknowledgments}

\appendix

\section{Changes to the perturbation equations}
\label{app:coeff}

The perturbation equations evolved in this work are those of Paper~I, with two modifications: We have reformulated the equations for $Q_3$ and $Q_4$ in the hydrodynamical part and we have added constraint damping as well as a damped gauge which changes the spacetime equations. Since we still evolve the identical set of perturbation variables, the boundary conditions presented in Paper I remain valid with no modification.

Instead of providing an entirely new list of coefficients, we will describe how the coefficients of Paper I need to be modified; we will keep the notation identical. The coefficients in Appendices D and E remain as they are, with the exception of one misprint in Paper~I; the coefficient $[\mathcal{B}|\mathcal{M}_{,\theta}]$ must read
\begin{align}
    [\mathcal{B}|\mathcal{M}_{,\theta}]
    & = \frac{1}{r} e^{-2\nu} \omega_{,\theta} \sin\theta.
\end{align}

The perturbation equations have been derived with Cadabra v2 \cite{2007hep.th....1238P, Peeters2018, 2007CoPhC.176..550P}.

\subsection{Modifications to the hydrodynamical equations}

In order to rewrite the coefficients of the hydrodynamics equations, we need the coefficients of the equation for $Q_6$; according to Eq.~(C4) in Paper~I, $Q_6 = \hat{g} \Sigma_Z a_Z Z$ with $Z \in \{Q_1, Q_2, \mcH, \mcK, \mcP, \mcW, \mcY\}$. Then, $\hat{g} = e^{-2\mu+2\nu} c_s^2 / (e^{2\nu} - e^{2\psi} r^2
\sin^2\theta \left( \Omega - \omega \right)^2 c_s^2)$ and the $a_Z$ are
\begin{align}
    a_{Q_1}
    & = e^{2\nu} + e^{2\psi} r^2 \sin^2\theta \left( \Omega^2 - \omega^2 \right),
    \nonumber \\
    a_{Q_2}
    & = - 2 e^{2\psi} r \sin\theta \left( \Omega - \omega \right),
    \nonumber \\
    a_\mcH
    & = 2 e^{2\nu} \kappa_2 - \left( \epsilon + p \right), \\
    a_\mcK
    & = - \left( \epsilon + p \right),
    \nonumber \\
    a_\mcP
    & = - \left( \epsilon + p \right),
    \nonumber \\
    a_\mcW 
    & = - 2 \kappa_2 e^{2\psi} r^2 \sin^2\theta \left( \Omega - \omega \right)^2 - \left( \epsilon + p \right),
    \nonumber \\
    a_\mcY 
    & = 2 \kappa_2 e^{2\nu+2\psi} r \sin\theta \left( \Omega - \omega \right), \nonumber
\end{align}
where $\kappa_2 = \left( u^t \right)^2 (\epsilon + p)$.
We also define the abbreviations
\begin{align}
    \Lambda_r      & := \frac{e^{2\mu-2\nu}}{1 - v^2} \left( \left[ Q_3 | Q_1 \right]
                      + \Omega r \sin\theta \left[ Q_3 | Q_2 \right] \right), \\
    \Lambda_\theta & := \frac{e^{2\mu-2\nu}\, r}{1 - v^2} \left( \left[ Q_4 | Q_1 \right]
                      + \Omega r \sin\theta \left[ Q_4 | Q_2 \right] \right),
\end{align}
with $v^2 = e^{-2\nu+2\psi} r^2 \sin^2\theta (\Omega - \omega)^2,$ as before. The equations for $Q_3$ and $Q_4$ are the same as in Paper~I except that we need to replace coefficients in the equation for $Q_3$,
\begin{align}
    \left[ Q_3 | Q_{6,r} \right]^{\rm new}
    & = 0,
    \\
    \left[ Q_3 | \Pi_{,r} \right]^{\rm new}
    & = - W,
    \\
    \left[ Q_3 | Q_6 \right]^{\rm new}
    & = \left[ Q_3 | Q_6 \right] + 2 \mu_{,r} - \left( 1 + v^2 \right) \Lambda_r,
    \\
    \left[ Q_3 | Z \right]^{\rm new}
    & = \left[ Q_3 | Z \right] - e^{-2\mu} \Lambda_r\, a_Z,
    \\
\intertext{and similarly in the equation for $Q_4$,}
    \left[ Q_4 | Q_{6,\theta} \right]^{\rm new}
    & = 0,
    \\
    \left[ Q_4 | \Pi_{,\theta} \right]^{\rm new}
    & = - \frac{W}{r},
    \\
    \left[ Q_4 | Q_6 \right]^{\rm new}
    & = \left[ Q_4 | Q_6 \right]
        + \frac{1}{r} \left[ 2 \mu_{,\theta} - \left( 1 + v^2 \right) \Lambda_\theta \right],
    \\
    \left[ Q_4 | Z \right]^{\rm new}
    & = \left[ Q_4 | Z \right] - \frac{1}{r} e^{-2\mu} \Lambda_\theta\, a_Z .
\end{align}
Analytically, the equations are identical; however their discretised variant is numerically more advantageous.

\subsection{Modifications to the spacetime equations}

In the derivation of the perturbation equations in the previous paper, the Hilbert condition, $f_\mu = 0$ was used in order to substitute first time derivatives of metric perturbations and simplify the equations; with the damped gauge, $f_\mu \ne 0$, and hence these terms need to be restored. Along with the constraint damping and the damped gauge, we have three additional terms that need to be added to each wave equation. The wave equation for the spacetime variable $\mcX \in \Xi$ then becomes
\begin{align}
    e^{2\mu-2\nu} \frac{\partial^2 \mcX}{\partial t^2}
        & = \sum_{\text{\Bicycle} \in \Sigma_1} \left[ \mcX | \text{\Bicycle} \right] \text{\Bicycle}
          + J_\mcX + D_\mcX + S_\mcX,
\end{align}
where $\Sigma_1$ is the set of all appearing spatial and temporal derivatives of the perturbation variables. $J_\mcX$ is to restore substitutions due to the Hilbert gauge and $D_\mcX$ and $S_\mcX$ account for the contributions of constraint damping and the damped gauge, respectively.

\begin{itemize}
    \item $J_\mcX$ restores the Hilbert condition. The expression for $\delta G_{\mu\nu}$ contains first time derivatives of the metric perturbations $\mcH$, $\mcL$, $\mcM$, and $\mcY$. In deriving the perturbation equations of Paper I, they were eliminated by means of the Hilbert condition $f_\mu = 0$ (cf. App. B in Paper I). The terms $J_\mcX$ undo this elimination; they are proportional to $f_\mu$, and the coefficients of Paper I together with $J_\mcX$ give the components of $\delta G_{\mu\nu}$ without any use of the Hilbert condition.
    
    \item $D_\mcX$ are the components of the constraint damping term $D_{\mu\nu}$. They are proportional to $\kappa_D C_\mu$.

    \item $S_\mcX$ are the components due to the gauge source term $H_\mu$ corresponding to the term $\tfrac{1}{2} \left( \nabla_\mu H_\nu + \nabla_\nu H_\mu - g_{\mu\nu} \nabla^\alpha H_\alpha \right)$ in the perturbed Einstein tensor, which vanished in the Hilbert gauge.
\end{itemize}

In order to keep the expressions for $J_\mcX$, $D_\mcX$, and $S_\mcX$ clear, we do not fully expand them in terms of the metric perturbation variables $\mcX$. Instead, we keep the gauge vector $f_\mu$, the gauge source $H_\mu$ and the constraint $C_\mu = f_\mu - H_\mu$ intact; however, we assume the azimuthal dependence $e^{im\varphi}$ to be factored out, hence, $\varphi$-derivatives appear as multiplications with $im$ in the expressions below. Further, in writing down the individual expressions, we introduce the shortcut
\begin{align}
    V_n := V_t + \omega V_\varphi
\end{align}
for any covector $V_\mu$.

The gauge source $H_\mu = \kappa_{\rm G}\, n^\nu h_{\mu\nu}$ has the components
\begin{align}
    \label{eq:gauge_source_n}
    H_n       & = \kappa_{\rm G} e^{\nu} \left( \mcK + \mcP + \mcW - \mcH \right),
    \\
    \label{eq:gauge_source_r}
    H_r       & = \kappa_{\rm G} e^{-\nu} \mcL,
    \\
    \label{eq:gauge_source_th}
    H_\theta  & = \kappa_{\rm G} e^{-\nu} r \mcM, 
    \\
    \label{eq:gauge_source_ph}
    H_\varphi & = - \kappa_{\rm G} e^{\nu+2\psi} r \sin\theta\, \mcY.
\end{align}

The terms that restore the Hilbert condition are
\begingroup
\allowdisplaybreaks
\begin{align}
    J_\mcA
    & = 2 \frac{e^{2\mu-2\psi}}{r\sin\theta} \nu_{,r} f_\varphi,
    \\
    J_\mcB
    & = 2 \frac{e^{2\mu-2\psi}}{r^2\sin\theta} \nu_{,\theta} f_\varphi,
    \\
    J_\mcH
    & = - im \omega e^{2\mu-2\nu} f_n
    + 2 \nu_{,r} f_r + \frac{2}{r^2} \nu_{,\theta} f_\theta,
    \\
    J_\mcK
    & = - 2 \nu_{,r} f_r,
    \\
    J_\mcL
    & = e^{2\mu} \left( 2 im \omega f_r - 2 \nu_{,r} f_n + \omega_{,r} f_\varphi \right)
    \\
    J_\mcM
    & = \frac{e^{2\mu}}{r} \left( 2 im \omega f_\theta - 2 \nu_{,\theta} f_n + \omega_{,\theta} f_\varphi \right)
    \\
    J_\mcP
    & = - \frac{2}{r^2} \nu_{,\theta} f_\theta,
    \\
    J_\mcQ
    & = - \frac{2}{r} \nu_{,r} f_\theta - \frac{2}{r} \nu_{,\theta} f_r,
    \\
    J_\mcW
    & = 0,
    \\
    J_\mcY
    & = - 2 im \omega \frac{e^{2\mu-2\psi-2\nu}}{r\sin\theta} f_\varphi
    \nonumber\\
    & \qquad
    + e^{-2\nu} r \sin\theta \left( \omega_{,r} f_r + \frac{1}{r^2}\omega_{,\theta} f_\theta \right).
\end{align}

The constraint damping terms are
\begin{align}
    D_\mcH & = - 2 \kappa_D e^{-\nu} C_n,
        \\
    D_\mcL & = \kappa_D e^{2\mu+\nu} C_r,
    \\
    D_\mcM & = \frac{\kappa_D}{r} e^{2\mu+\nu} C_\theta,
    \\
    D_\mcY & = - \frac{\kappa_D}{r\sin\theta} e^{2\mu-\nu-2\psi} C_\varphi.
\end{align}
The terms $D_\mcX$ for the other six variables vanish. All constraint damping terms are proportional to $\kappa_D$.

\begin{align}
    S_\mcA
    & = \frac{e^{2\mu-2\psi}}{r\sin\theta} \left[ H_{\varphi,r} + im H_r
           - 2 \left( \psi_{,r} + \frac{1}{r} \right) H_\varphi \right]
    \nonumber\\
    & \qquad
           - e^{2\mu-2\nu} \omega_{,r} r \sin\theta H_n,
    \\
    S_\mcB
    & = \frac{e^{2\mu-2\psi}}{r^2\sin\theta} \left[ H_{\varphi,\theta} + im H_\theta
           - 2 \left( \psi_{,\theta} + \cot\theta \right) H_\varphi \right]
    \nonumber\\
    & \qquad
           - e^{2\mu-2\nu} \omega_{,\theta} \sin\theta H_n,
    \\
    S_\mcH
    & = \frac{1}{2} e^{2\mu-2\nu} \left( H_{n,t} + im \omega H_n \right)
        + \frac{im e^{2\mu-2\psi}}{2 r^2 \sin^2\theta} H_\varphi
    \nonumber\\
    & \qquad
        + \frac{1}{2} H_{r,r} + \frac{1}{2} \left( \psi_{,r} - \nu_{,r} + \frac{2}{r} \right) H_r
    \nonumber\\
    & \qquad
        + \frac{1}{2r^2} \left[ H_{\theta,\theta} + \left( \psi_{,\theta} - \nu_{,\theta} + \cot\theta \right) H_\theta \right],
    \\
    S_\mcK
    & = - \frac{1}{2} e^{2\mu-2\nu} \left( H_{n,t} + im \omega H_n \right)
        + \frac{im e^{2\mu-2\psi}}{2 r^2 \sin^2\theta} H_\varphi
    \nonumber\\
    & \qquad
           - \frac{1}{2} H_{r,r} + \frac{1}{2} \left( 2\mu_{,r} + \nu_{,r} + \psi_{,r} + \frac{2}{r} \right) H_r
    \nonumber\\
    & \qquad
        + \frac{1}{2r^2} \left[ H_{\theta,\theta} + \left( \nu_{,\theta} + \psi_{,\theta} - 2\mu_{,\theta} + \cot\theta \right) H_\theta \right],
    \\
    S_\mcL
    & = - e^{2\mu} \left( H_{n,r} + H_{r,t} + im \omega H_r - 2 \nu_{,r} H_n \right),
    \\
    S_\mcM
    & = - \frac{e^{2\mu}}{r} \left( H_{n,\theta} + H_{\theta,t} + im \omega H_\theta - 2 \nu_{,\theta} H_n \right),
    \\
    S_\mcP 
    & = - \frac{1}{2} e^{2\mu-2\nu} \left( H_{n,t} + im \omega H_n \right)
        + \frac{im e^{2\mu-2\psi}}{2 r^2 \sin^2\theta} H_\varphi
    \nonumber\\
    & \qquad
        + \frac{1}{2} H_{r,r} + \frac{1}{2} \left( \nu_{,r} + \psi_{,r} - 2\mu_{,r} \right) H_r
    \nonumber\\
    & \qquad
        - \frac{1}{2r^2} \left[ H_{\theta,\theta} - \left( 2\mu_{,\theta} + \nu_{,\theta} + \psi_{,\theta} + \cot\theta \right) H_\theta \right],
    \\
    S_\mcQ
    & = - \frac{1}{r} \left( H_{r,\theta} + H_{\theta,r} \right)        
        + \frac{2}{r} \mu_{,\theta} H_r + \frac{2}{r} \left( \mu_{,r} + \frac{1}{r} \right) H_\theta,
    \\
    S_\mcW
    & = - \frac{1}{2} e^{2\mu-2\nu} \left( H_{n,t} + im \omega H_n \right)
        - \frac{im e^{2\mu-2\psi}}{2 r^2 \sin^2\theta} H_\varphi
    \nonumber\\
    & \qquad
        + \frac{1}{2} H_{r,r} + \frac{1}{2} \left( \nu_{,r} - \psi_{,r} \right) H_r
    \nonumber\\
    & \qquad
        + \frac{1}{2r^2} \left[ H_{\theta,\theta} + \left( \nu_{,\theta} - \psi_{,\theta} - \cot\theta \right) H_\theta \right],
    \\
    S_\mcY
    & = \frac{e^{2\mu-2\nu-2\psi}}{r\sin\theta} \left( H_{\varphi,t} + im \omega H_\varphi + im H_n \right)
    \nonumber\\
    & \qquad
        - e^{-2\nu} r \sin\theta \left( \omega_{,r} H_r + \frac{1}{r^2} \omega_{,\theta} H_\theta \right).
\end{align}
\endgroup
The strength $\kappa_G$ of the damped gauge does not appear explicitly in the expressions for the $S_\mcX$; it is implicitly present in the gauge source $H_\mu$, cf.~\cref{eq:gauge_source_n,eq:gauge_source_r,eq:gauge_source_th,eq:gauge_source_ph}. With $\kappa_G = 0$, all $S_\mcX = 0$ and the damped gauge would be turned off.

Keep in mind that both $\kappa_D$ and $\kappa_G$ carry an implicit $r$-dependence via the radial taper. This is important for radial derivatives $H_{\mu,r}$ of the gauge vector.

\end{document}